\documentclass[preprint,12pt,nopreprintline]{elsarticle}
\usepackage[T1]{fontenc}
\usepackage{lmodern,amsmath,amssymb,bm,booktabs,array,graphicx,xcolor,placeins,microtype,xurl}
\usepackage[hidelinks]{hyperref}
\usepackage{setspace,geometry}
\biboptions{numbers,sort&compress}
\newcommand{\Pe}{\mathrm{Pe}}
\usepackage{lineno}
\usepackage{tabularx}
\newtheorem{proposition}{Proposition}
\newtheorem{corollary}{Corollary}

\journal{Applied Mathematical Modelling}
\hypersetup{hypertexnames=false,pdfauthor={Carlos Prieto},pdftitle={A time-domain multipole expansion for ground heat exchangers under changing groundwater velocity}}
\newcommand{\dd}{\mathrm{d}}
\newcommand{\ii}{\mathrm{i}}

\begin{document}
\setstretch{1.0}
\setlength{\textfloatsep}{11pt plus 2pt minus 2pt}
\setlength{\intextsep}{9pt plus 2pt minus 2pt}
\setlength{\abovedisplayskip}{7pt plus 2pt minus 2pt}
\setlength{\belowdisplayskip}{7pt plus 2pt minus 2pt}
\begin{frontmatter}
\title{A time-domain multipole expansion for ground heat exchangers under changing groundwater velocity}
\author[aff]{Carlos Prieto\corref{cor}}
\ead{carlos.prieto.cz@gmail.com}
\affiliation[aff]{organization={Independent Researcher},city={Ottawa},state={Ontario},country={Canada}}
\cortext[cor]{Corresponding author. ORCID: 0000-0002-7257-3313.}
\begin{abstract}
A semi-analytical method is presented for transient heat transfer in ground heat exchangers subjected to changes in groundwater speed and direction. The transient multipole expansion for $N$ circular pipes in the grout is coupled to a spectral solution in the unbounded ground. Separation of variables in the transformed advection--diffusion equation retains the radial and angular dependence of the squared groundwater speed. For any nonzero regional velocity, the lowest even angular mode has infinitely many discrete decay rates accumulating at the lower limit of the continuous spectrum. At each change in velocity, the ground temperature distribution is projected onto the modes of the new flow to determine the contribution of previously stored heat to the wall heat flux. For a single U-tube, a bound is derived for the error in fluid temperature caused by averaging a gradually varying groundwater velocity over successive intervals. Independent finite element solutions verify the method for single and parallel U-tubes. In two calculations for a single U-tube, groundwater flow was reversed after 31.25 and 78.13~h of heat injection at 40~W/m. The return temperatures differed by only 0.011~K at reversal. After 46.1~h of reversed flow, the difference reached 0.482~K as groundwater carried heat stored farther downstream back toward the borehole. When flow was reversed after 7.81~h of heating, the return temperature initially exceeded that for continued flow in the original direction. The difference changed sign as the effect of pipe orientation became predominant.
\end{abstract}
\end{frontmatter}

\section{Introduction}
Ground heat exchangers (GHEs) transfer heat between a circulating fluid and the ground through pipes placed in grouted boreholes. The fluid temperature depends on the heat transfer rates at the pipes and on the distribution of heat previously stored in the grout and the ground. In an aquifer, groundwater also transports this heat. Gigot et al.~\cite{gigot2023} measured the preferential development of the thermal plume in the direction of groundwater flow. This direction is not necessarily constant. Boutt and Fleming~\cite{boutt2009} observed reversals of the hydraulic gradient in a shallow aquifer subjected to daily variations in river stage. Following such a reversal, groundwater can carry heat stored downstream back toward the borehole.

The thermal response of a borefield is commonly evaluated by superposition of successive load increments~\cite{eskilson1987}. The borehole thermal resistance relates the fluid temperature to the mean borehole wall temperature~\cite{hellstrom1991}. Claesson and Hellstr\"om~\cite{claesson2011b} obtained the steady-state thermal resistances by expanding the temperature around each pipe in multipoles. At short times, however, part of the heat supplied by the fluid is stored in the borehole~\cite{yavuzturk1999,lilai2013}, and the heat transfer rate at the borehole wall differs from the sum of the heat transfer rates at the pipes.

BniLam and Al-Khoury~\cite{bnilam2016} used a spectral method to evaluate the response of a single U-tube to a variable heat load, including the heat generated by friction in the pipes. Prieto and Cimmino~\cite{prieto2021} extended the multipole method to transient conduction by expanding the spatial eigenfunctions about the pipe and borehole centers, with the time dependence of each quasi-orthogonal eigenfunction evaluated separately. Rivero and Hermanns~\cite{riveroemm} developed an enhanced multipole method in the Laplace domain to account for thermal storage during short periods of peak demand. Both multipole methods retain the individual pipe locations.

Diao et al.~\cite{diao2004} evaluated the temperature around a line source in a uniform groundwater flow. Molina-Giraldo et al.~\cite{molinagiraldo2011} considered the finite length of the source, and Pasquier and Lamarche~\cite{pasquier2022} obtained analytical expressions for the moving infinite line source. Al-Khoury et al.~\cite{alkhoury2020} developed a spectral solution for a cylindrical source with a prescribed temperature or heat flux. These models do not consider the deflection of groundwater along the wall of an impermeable borehole. For cylinders, Norminton~\cite{normboundary} considered steady-state heat transfer in potential flow, while Sano~\cite{sano1980} and Kimura~\cite{kimura89} treated transient heat transfer in saturated porous media. In a grouted GHE, however, the heat load is applied at the pipes. Heat exchange between the grout and the ground thus determines the temperature and heat flux distributions along the borehole wall.

Prieto and Cimmino~\cite{prieto2022b} introduced the velocity distribution around the borehole into the transient multipole formulation. In the transformed heat equation for the ground, the coefficient proportional to the square of the local groundwater speed was approximated by a fitted constant. The problem left open in that formulation was to evaluate the transient wall heat flux while retaining the spatial variation of this coefficient. Rico and Hermanns~\cite{ricoate,rico24,rico25} analyzed heat transfer under creeping and strong groundwater flows, and Hermanns and Rico~\cite{tfec} used Mathieu functions in an asymptotic treatment at Péclet numbers of order unity. For a fixed regional velocity, the relation between temperature and heat flux at the wall can also be evaluated at complex frequencies~\cite{laplace} and inverted numerically~\cite{hermannsinv}.

For a prescribed time-varying groundwater velocity, the heat equation remains linear. However, the response to a load increment depends on both the time of application and the elapsed time. Beaudry et al.~\cite{beaudry2021} combined fluid temperature response functions for successive hydraulic conditions with a correction during the transition. Soltan Mohammadi et al.~\cite{soltan2024} accounted for changes in groundwater speed in a moving finite line source model of a borefield. A change in velocity modifies the advection term, whereas the ground temperature remains continuous. The subsequent wall heat flux thus depends on the temperature distribution established before the change.

In this paper, the transient multipole expansion of Prieto and Cimmino~\cite{prieto2021,prieto2022b} is extended to changes in groundwater speed and direction. The circular harmonics are retained for the $N$ pipes in the grout. In the ground, the transformed heat equation is separated while retaining the radial and angular dependence of the squared groundwater speed. The discrete and continuous parts of the radial spectrum give the wall heat flux for each angular mode. At each change in velocity, the ground temperature is projected onto the modes of the new flow. For gradual changes, a bound is derived for the error in fluid temperature due to averaging the velocity over successive intervals.

The semi-analytical method is verified against independent finite element (FE) solutions. The effects of pipe orientation and previously stored heat on the return temperature following flow reversal are evaluated separately.

\section{Physical problem}\label{sec:problem}
\begin{figure}[!htbp]\centering
\includegraphics[trim={4.000000bp 4.000000bp 3.999057bp 3.999755bp}]{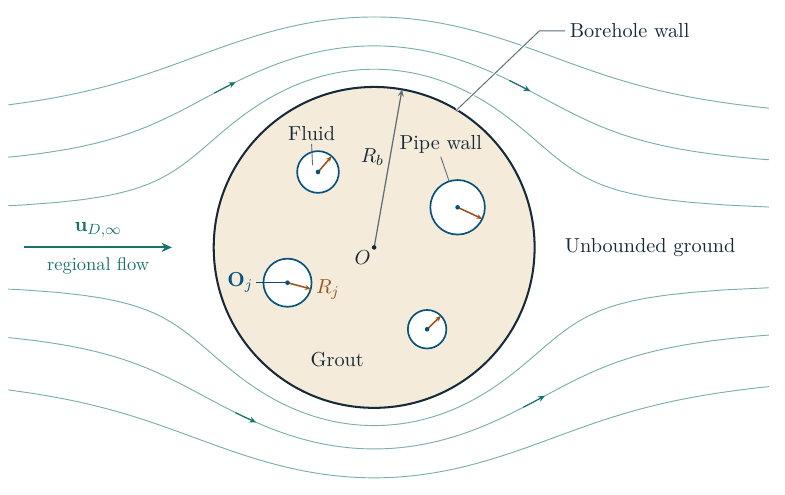}
\caption{Borehole cross-section and groundwater streamlines. Dots and radial arrows indicate pipe centers and outer radii, respectively. The regional Darcy flux $\mathbf u_{D,\infty}$ is directed to the right.}\label{f:geometry}
\end{figure}

Figure~\ref{f:geometry} shows a circular borehole of radius $R_b$ centered at $\mathbf O$, with $N$ disjoint circular pipes. Each pipe has center $\mathbf O_j$, outer radius $R_j$, and thermal resistance $E_j$ (m\,K/W) between the fluid and the outer pipe wall. The grout is impermeable, and the saturated ground extends to infinity.

The groundwater and the solid matrix are assumed to be in local thermal equilibrium. The effective thermal conductivity $k_i$, volumetric heat capacity $c_i$, and thermal diffusivity $\alpha_i=k_i/c_i$ are uniform, isotropic, and constant in the grout ($i=g$) and ground ($i=s$). Mechanical dispersion, axial conduction, and heat storage in the fluid and pipe walls are neglected.

\subsection{Dimensionless variables and groundwater flow}
Let $T_i(\mathbf x^d,t)$ denote the temperature in material $i$ at time $t$ (s) and position $\mathbf x^d$ (m) relative to the borehole center. The initial temperature $T_0$ is uniform. For a reference heat transfer rate per unit length $q'_0>0$ (W/m), the dimensionless variables and groups are
\begin{equation}
 \begin{gathered}
 \mathbf x=\mathbf x^d/R_b,\qquad \tau=\alpha_s t/R_b^2,\qquad
 \theta_i=k_s(T_i-T_0)/q'_0,\\
 d=\alpha_g/\alpha_s,\qquad \lambda=k_g/k_s,\qquad
 \Pe=c_w|\mathbf u_{D,\infty}|R_b/k_s ,
 \end{gathered}
 \label{p:scales}
\end{equation}
where $c_w$ is the volumetric heat capacity of groundwater, $\mathbf u_{D,\infty}$ is the regional Darcy flux, and $\Pe$ is the regional Péclet number. The dimensionless coordinates are $\mathbf x=(x,y)$ for a point in the cross-section and $(x_j,y_j)$ for the pipe center $\mathbf O_j$. The polar angle $\varphi$ and flow angle $\gamma$ are measured counterclockwise from the positive $x$-axis (east).

The dimensionless regional velocity $\mathbf p=\Pe(\cos\gamma,\sin\gamma)$ is piecewise constant in time (Section~\ref{sec:continuous}). At $\Pe=0$, $\gamma$ is arbitrary. With $r=|\mathbf x|$, the velocity potential for a unit stream at angle $\gamma$ is
\begin{equation}
 \Phi_\gamma(r,\varphi)=(r+r^{-1})\cos(\varphi-\gamma).
 \label{p:bearing}
\end{equation}
The dimensionless transport velocity $\Pe\nabla\Phi_\gamma$ is assumed to adjust instantaneously. For a hydraulic diffusivity $D_h$, the adjustment time of order $R_b^2/D_h$ must be short compared with the duration of the change in flow. An abrupt reversal represents the limiting case. Mechanical dispersion is negligible when the ratio of dispersive to conductive transport coefficients $c_w\alpha_L|\mathbf u_{D,\infty}|/k_s=\Pe\,\alpha_L/R_b$ is small, where $\alpha_L$ is the longitudinal thermal dispersivity~\cite{vandenbohede}.

\subsection{Heat transfer in the grout and the ground}
The temperature rises in the grout and ground satisfy
\begin{align}
 \partial_\tau\theta_g&=d\Delta\theta_g &&\text{in the grout},\nonumber\\
 \partial_\tau\theta_s+\Pe(\tau)\nabla\Phi_{\gamma(\tau)}\cdot\nabla\theta_s&=\Delta\theta_s && (r>1),\label{p:ground}\\
 \theta_g=\theta_s=w,\qquad \lambda\partial_r\theta_g&=\partial_r\theta_s && (r=1).
 \label{p:interface}
\end{align}
Initially, $\theta_g=\theta_s=0$, and $\theta_s\to0$ at infinity for any finite time. Equation~\eqref{p:interface} imposes continuity of temperature and heat flux at the borehole wall, where $w(\varphi,\tau)$ is the dimensionless wall temperature rise. Since the groundwater velocity is tangent to the wall, $q_w=-\partial_r\theta_s(1^+,\varphi,\tau)$ is the total dimensionless wall heat flux, taken as positive toward the ground.

\subsection{Pipes and circulating fluid}
Let $F_j$ denote the dimensionless fluid temperature rise in pipe $j$, and $W_j$ the circumferential mean of $\theta_g$ at the outer pipe wall of dimensionless radius $a_j=R_j/R_b$. With the unit normal $\mathbf n_j$ directed away from the pipe center, the Robin boundary condition and the dimensionless heat transfer rate $Q_j$ are
\begin{equation}
 \theta_g-\beta_j\partial_{n_j}\theta_g=F_j,\qquad
 Q_j=g_j(F_j-W_j),\qquad
 \beta_j=2\pi k_g E_j a_j,\quad g_j=\frac{2\pi\lambda a_j}{\beta_j},
 \label{p:pipe}
\end{equation}
where $\beta_j$ and $g_j=1/(k_s E_j)$ are the dimensionless Robin length and fluid-to-outer-pipe-wall conductance, respectively. The heat transfer rate per unit length $q'_0 Q_j$ is positive for heat injection into the grout.

For parallel U-tubes, $s_b$ and $r_b$ denote the supply and return pipes of branch $b$. Each branch receives a fraction $f_b>0$ of the total circulating-fluid capacity rate, with $\sum_b f_b=1$. In a U-tube, the temperature difference between the legs varies with depth and vanishes at the bend. In the cross-sectional model, the fluid temperatures in the two legs are taken as the supply and return temperatures at the borehole head. For a common dimensionless supply temperature rise $S$, the fluid energy balances are
\begin{equation}
 F_{s_b}=S,\qquad
 f_b(S-F_{r_b})=\chi(Q_{s_b}+Q_{r_b}),\qquad
 \sum_{j=1}^N Q_j=\hat q,\qquad \chi=\frac{k_s H_b}{\dot m c_p},
 \label{p:circuit}
\end{equation}
where $\hat q=q'/q'_0$ is the dimensionless load, $q'$ is the line load (W/m), $H_b$ is the borehole length (m), $\dot m$ is the total mass flow rate, and $c_p$ is the fluid specific heat capacity. The product $\dot m c_p$ is the capacity rate (W/K). Summing the branch balances gives the dimensionless temperature rise of the mixed return fluid,
\begin{equation}
 F_{\rm ret}=\sum_b f_b F_{r_b}=S-\chi\hat q .
 \label{p:return}
\end{equation}
Thus, $\chi$ is the dimensionless temperature drop from supply to return at unit load. For a single U-tube, $f_1=1$ and $F_{\rm ret}=F_{r_1}$. A difference $\Delta F_{\rm ret}$ between two calculations corresponds to $\Delta T_{\rm ret}=(q'_0/k_s)\Delta F_{\rm ret}$ in kelvin.

Since heat storage in the fluid is neglected, a change in load can result in an instantaneous change in $F_j$. Comparisons at times on the order of the fluid transit time therefore assess only the cross-sectional model.

\section{Transient multipole formulation}\label{sec:multipole}
The problem is separated into two parts: (i) the grout, where the temperature is obtained from heat potentials distributed along the pipe and borehole walls, and (ii) the ground, where the wall heat flux is determined for a given variation of the wall temperature $w$ with angle and time. Continuity of heat flux then determines $w$.

\subsection{Circular heat potentials}
Let $\Gamma_j$ denote the wall of pipe $j$ and $\Gamma_b$ the borehole wall. For $\mathcal I=\{1,\ldots,N,b\}$, a single-layer density $\sigma_j$ on each circle gives the grout temperature rise,
\begin{equation}
 \theta_g(\mathbf x,\tau)=
 \sum_{j\in\mathcal I}\int_0^\tau\int_{\Gamma_j}
 G_d(\mathbf x-\mathbf y,\tau-\tau')\sigma_j(\mathbf y,\tau')\,\dd\ell_y\,\dd\tau',\quad
 G_d(\mathbf x,u)=\frac{\exp[-|\mathbf x|^2/(4du)]}{4\pi du},
 \label{m:layer}
\end{equation}
where $G_d$ is the two-dimensional heat kernel, $\dd\ell_y$ is the arc length element at the source point $\mathbf y$, and $u=\tau-\tau'$ is the interval between the source time $\tau'$ and the observation time $\tau$. Each potential vanishes initially and satisfies the heat equation away from its source circle. The densities $\sigma_j$ are auxiliary unknowns. The heat transfer rate $Q_j$ is obtained by integrating the heat flux on the grout side of pipe $j$.

For a source circle $\Gamma_a$ of dimensionless radius $a$, let $(\rho,\varphi_a)$ be the target position relative to its center and $\xi$ the source angle. Expanding the density in $\exp(\ii n\xi)$, where $n$ is the integer angular order and $\ii^2=-1$, retains the circular harmonics of Prieto and Cimmino~\cite{prieto2021}. Here, however, the radial dependence of each harmonic is obtained by integrating the heat kernel around the source circle. Since $|\mathbf x-\mathbf y|^2=\rho^2+a^2-2a\rho\cos(\xi-\varphi_a)$, the integral representation of the modified Bessel function $I_{|n|}$~\cite{dlmf} gives
\begin{align}
 \int_{\Gamma_a}G_d(\mathbf x-\mathbf y,u)\exp(\ii n\xi)\,\dd\ell_y
 &=\exp(\ii n\varphi_a)\frac{a}{2du}\exp[-(\rho-a)^2/(4du)]
                   \exp(-z)I_{|n|}(z),\nonumber\\
 z&=\frac{a\rho}{2du}.
 \label{m:harmonic}
\end{align}
On the source circle, a density of order $n$ thus contributes only to the temperature harmonic of the same order. At short times, the leading term of the kernel is $(4\pi du)^{-1/2}$ for each fixed order. For an off-center pipe, the same expression is evaluated in the coordinates of that pipe and projected onto the target circle. The heat transfer between circles therefore depends on the spacing and orientation of the pipes.

The single-layer potential is continuous across each circle, whereas its radial derivative is discontinuous~\cite{costabel}. With the derivative directed away from the center of each circle, its local contribution on the grout side is $-\sigma_j/(2d)$ at a pipe and $+\sigma_b/(2d)$ at the borehole wall. Let $\sum_j\mathcal S_{ij}\sigma_j$ and $\sum_j\mathcal D_{ij}\sigma_j$ denote the temperature and its radial derivative, respectively, on the grout side of circle $i$ in Equation~\eqref{m:layer}. The coupled boundary equations are
\begin{align}
 \sum_{j\in\mathcal I}(\mathcal S_{ij}-\beta_i\mathcal D_{ij})\sigma_j&=F_i,
       &&i=1,\ldots,N,\nonumber\\
 w=\sum_{j\in\mathcal I}\mathcal S_{bj}\sigma_j,\qquad
 \lambda\sum_{j\in\mathcal I}\mathcal D_{bj}\sigma_j+\mathcal T_{\mathbf p}w&=0,
       &&\mathcal T_{\mathbf p}w=q_w=-\partial_r\theta_s(1^+,\varphi,\tau).
 \label{m:system}
\end{align}
The first line of Equation~\eqref{m:system} imposes the Robin boundary condition at each pipe. The second gives the temperature and imposes continuity of heat flux at the borehole wall. The operator $\mathcal T_{\mathbf p}$ relates $q_w$ to $w$ in the ground and is independent of the pipe configuration for a given groundwater velocity history. Once it is known, Equations~\eqref{p:pipe}, \eqref{p:circuit}, and~\eqref{m:system} determine the densities, the pipe heat transfer rates, and the fluid temperatures.

\subsection{Separation in the disturbed groundwater flow}
Over an interval of constant groundwater velocity, let $k=\Pe/2$ and $\vartheta=\varphi-\gamma$. The pipe coordinates are fixed to the borehole, whereas $\vartheta$ is measured from the flow direction. The velocity potential is thus $\Phi=(r+r^{-1})\cos\vartheta$. The advection term is removed by introducing the transformed temperature rise $v=\exp(-k\Phi)\theta_s$. Since $\Delta\Phi=0$, Equation~\eqref{p:ground} becomes
\begin{equation}
 \partial_\tau v=\Delta v-k^2|\nabla\Phi|^2v,\qquad
 |\nabla\Phi|^2=1-2r^{-2}\cos(2\vartheta)+r^{-4}.
 \label{m:gauge}
\end{equation}
Norminton~\cite{normboundary} used this substitution for steady-state heat transfer from a cylinder. In the transient problem, Equation~\eqref{m:gauge} retains the two stagnation points and the increased speed at the flanks of the borehole. To separate the angular coordinate, the transformed temperature is expanded as
\begin{equation}
 v(r,\vartheta,\tau)=\sum_m u_m(r,\tau)A_m(\vartheta),
 \label{m:expand}
\end{equation}
where $u_m$ is the radial amplitude of the real $2\pi$-periodic angular function $A_m$. Substitution into Equation~\eqref{m:gauge} gives the angular term $r^{-2}u_m[A_m''+2k^2\cos(2\vartheta)A_m]$ for each mode. Separation requires the expression in brackets to be proportional to $A_m$. With $-a_m^\theta$ as the separation constant, the angular equation and normalization are
\begin{equation}
 -A_m''-2k^2\cos(2\vartheta)A_m=a_m^\theta A_m,\qquad
 \langle A_m,A_l\rangle_\vartheta=\delta_{ml},\qquad
 \langle f,g\rangle_\vartheta=\int_0^{2\pi}\overline f\,g\,\frac{\dd\vartheta}{2\pi}.
 \label{m:angular}
\end{equation}
Here, primes denote differentiation with respect to $\vartheta$, $\delta_{ml}$ is the Kronecker delta, and the overbar denotes complex conjugation. The functions $A_m$ are even or odd Mathieu functions with characteristic values $a_m^\theta$. By orthogonality, $u_m=\langle A_m,v\rangle_\vartheta$. Its value at the wall is $b_m(\tau)=\langle A_m,\exp(-2k\cos\vartheta)w(\vartheta+\gamma,\tau)\rangle_\vartheta$. Using Equation~\eqref{m:angular} in Equation~\eqref{m:gauge} yields
\begin{equation}
 \partial_\tau u_m=-L_m u_m,\qquad
 L_m=-\frac1r\partial_r(r\partial_r)+k^2+\frac{a_m^\theta}{r^2}+\frac{k^2}{r^4},
 \quad u_m(1,\tau)=b_m(\tau),
 \label{m:radial}
\end{equation}
where $L_m$ is the radial differential operator for mode $m$. The transformed wall heat flux is $q_m=-\partial_r u_m(1,\tau)$. Since $\partial_r\Phi(1,\vartheta)=0$, the dimensionless wall heat flux is $q_w=\exp(2k\cos\vartheta)\sum_m q_m A_m$. Note that even a uniform wall temperature generally requires several angular modes. Since the angular problem depends only on speed, a change in direction rotates the eigenfunctions relative to the pipes.

\section{Spectral measure of the unbounded ground}\label{sec:spectrum}
This section relates the transformed wall temperature $b_m$ to the transformed wall heat flux $q_m$ at constant groundwater velocity.

\subsection{Response to a change in wall temperature}
At constant velocity, the response to an increment in $b_m$ depends only on the time elapsed since the increment was applied. The heat flux is thus obtained by temporal superposition. The spectral measure determines the contribution of each decay rate to the response.

For $k>0$ and angular mode $m$, the radial inner product is defined as $\langle f,g\rangle_r=\int_1^\infty \overline{f}g\,r\,\dd r$. For functions that vanish at the wall, the energy form of the radial operator in Equation~\eqref{m:radial} is
\begin{equation}
 \mathcal K_m(f,g)=\int_1^\infty\left[\overline{f'}g'
       +\left(k^2+\frac{a_m^\theta}{r^2}+\frac{k^2}{r^4}\right)\overline f g\right]r\,\dd r .
 \label{s:form}
\end{equation}
It follows from the angular Rayleigh quotient that $a_m^\theta>-2k^2$. The radial potential is thus positive and approaches $k^2$ at infinity.

The solution is separated into a steady-state part that satisfies the wall temperature and a transient part that vanishes at the wall. For a unit wall amplitude, let $H_m(r)$ denote the decaying solution of $L_m H_m=0$ with $H_m(1)=1$. The corresponding steady-state modal heat flux is $Z_{0m}=-H_m'(1)$. If the test function $f$ vanishes at the wall, $\mathcal K_m(f,H_m)=0$. Since $u_m-H_m b_m$ vanishes at the wall, substitution into Equation~\eqref{m:radial} gives a source term $-H_m\dot b_m$, where the dot denotes differentiation with respect to $\tau$. For initially undisturbed ground, adding $H_m b_m$ to the solution for this difference gives
\begin{equation}
 u_m(\tau)=H_m b_m(\tau)
   -\int_{[0,\tau]}\exp[-(\tau-\tau')L_m]H_m\,\dd b_m(\tau').
 \label{s:duhamel}
\end{equation}
The Stieltjes integral includes any jump at $\tau=0$. At a discontinuity in wall temperature, the one-sided limits of the heat flux are considered.

For a dimensionless decay rate $\eta$, let $\phi_\eta$ denote the solution of $L_m\phi_\eta=\eta\phi_\eta$ normalized by $\phi_\eta(1)=0$ and $\phi_\eta'(1)=1$. The corresponding boundary spectral measure $\rho_m$ assigns a weight to each interval of decay rates~\cite{teschl}. Green's identity between $H_m$ and $\phi_\eta$ gives $\eta\langle H_m,\phi_\eta\rangle_r=1$. The squared radial norm of $H_m$ is thus $\int_{(0,\infty)}\eta^{-2}\,\dd\rho_m(\eta)<\infty$. Taking the negative radial derivative of the spectral expansion in Equation~\eqref{s:duhamel} at the wall yields
\begin{align}
 q_m(\tau)&=Z_{0m}b_m(\tau)+\int_{[0,\tau]}D_m(\tau-\tau')\,\dd b_m(\tau'),\label{s:flux}\\
 D_m(u)&=\int_{(0,\infty)} \exp(-\eta u)\frac{\dd\rho_m(\eta)}{\eta}, \qquad u>0 .
 \label{s:memory}
\end{align}
For a unit step in $b_m$, $D_m(u)$ is the excess over the steady-state heat flux $Z_{0m}$ at time $u$ after the step. Since $\rho_m$ is positive, $(-1)^jD_m^{(j)}(u)\ge0$ for all integers $j\ge0$. The excess flux of each transformed mode thus decreases monotonically following a positive unit step. The physical flux $q_w$ is a weighted sum of the modal responses.

\subsection{Continuous distribution of radial decay rates}\label{s:continuum}
For $\eta>k^2$, the radial solutions are oscillatory at large distances, with radial wavenumber $h=\sqrt{\eta-k^2}$. The outgoing solution $U(r,h)$ is chosen such that $U\sim\exp(\ii hr)/\sqrt{hr}$ at infinity, which gives the normalization $r\operatorname{Im}(\overline{U}U')=1$ at every radius. The regular solution is then $\phi_\eta(r)=\operatorname{Im}[\overline{U(1,h)}U(r,h)]$, with far-field amplitude $|U(1,h)|/\sqrt{hr}$. Normalization with respect to the Dirac delta function in the radial inner product gives $\pi|U(1,h)|^2\delta(h-h')/(2h)$. Taking the reciprocal of this weight and using $\dd\eta=2h\,\dd h$, the continuous spectral density is
\begin{equation}
 \rho_m'(\eta)=\frac{1}{\pi |U(1,h)|^2}.
 \label{s:densityU}
\end{equation}
The same relation follows from the imaginary part of the Weyl logarithmic derivative $U'(1,h)/U(1,h)$~\cite{teschl}. The continuous density is thus only dependent on the radial amplitude at the wall.

This amplitude can be expressed in closed form using the modified Mathieu cross-product expansion~\cite{mathieudlmf}. For a spectral parameter $\zeta$, let $p^2=k^2-\zeta$ with $\Re p>0$ and define
\begin{align}
 S_\ell(r;p)&=\sum_{j\in\mathbb Z}c_j K_{\nu+j+\ell}(pr)I_{\ell-j}(k/r),\label{s:bessel}\\
 [(\nu+2j)^2-a_m^\theta]c_j+kp(c_{j-1}+c_{j+1})&=0.
 \label{s:rec}
\end{align}
Here, $K_\nu$ is the modified Bessel function of the second kind, $\nu$ is a Mathieu characteristic exponent, and $c_j$ are the Fourier coefficients minimal at both ends of the recurrence. The offset $\ell$ is any integer with $c_\ell\ne0$. The same radial functions are used in the frequency-domain solution~\cite{laplace}, and the recurrence is derived in \ref{app:product}.

To apply Equation~\eqref{s:densityU}, the wall amplitude must have the same normalization at infinity as $U$. Continuing to $p=-\ii h$ from $\Re p>0$ selects the outgoing solution. As $r\to\infty$, $I_{\ell-j}(k/r)\to\delta_{\ell j}$, and the leading term is $c_\ell[\pi/(-2\ii h r)]^{1/2}\exp(\ii hr)$. The density is therefore given explicitly by
\begin{equation}
 \boxed{\displaystyle
 \rho_m'(k^2+h^2)=\frac{|c_\ell|^2}{2|S_\ell(1;-\ii h)|^2}.}
 \label{s:besseldensity}
\end{equation}
The normalization of the coefficients cancels in this ratio. If $c_\ell=0$, the leading term at infinity vanishes, and another offset with $c_\ell\ne0$ is used or the ratio is evaluated by continuity.

\subsection{Discrete radial modes}
The sign of $a_m^\theta$ determines whether the wall heat flux also includes discrete radial modes.
\begin{proposition}\label{pr:rates}
For $k>0$, an angular characteristic value $a_m^\theta<0$ gives infinitely many discrete radial decay rates in $(0,k^2)$ accumulating at $k^2$. For $a_m^\theta\ge0$, there are no rates below $k^2$. For the lowest even angular mode, $a_0^\theta<0$ for every $k>0$.
\end{proposition}

The proof is given in \ref{app:proof-rates}. Discrete rates thus exist at every nonzero groundwater speed, even when those nearest $k^2$ cannot be separated numerically.

The discrete rates $\eta_j$ satisfy $S_\ell(1;\kappa_j)=0$ for a nontrivial decaying solution, where $\kappa_j=\sqrt{k^2-\eta_j}$. The corresponding positive boundary weights $w_j$ are
\begin{equation}
 w_j=\frac{|\partial_rS_\ell(1;\kappa_j)|^2}
             {\int_1^\infty |S_\ell(r;\kappa_j)|^2r\,\dd r}
     =\frac{2\kappa_j\partial_rS_\ell(1;\kappa_j)}
             {\partial_\kappa S_\ell(1;\kappa_j)} .
 \label{s:mass}
\end{equation}
The first expression is the squared derivative at the wall of an eigenfunction with unit radial norm. The second follows by taking the negative residue of the wall logarithmic derivative in $\eta=k^2-\kappa^2$. At a simple zero, a differentiable nonzero complex factor multiplying $S_\ell$ cancels in the ratio, since the term containing its derivative is proportional to $S_\ell(1;\kappa_j)$.

Combining Equations~\eqref{s:memory}, \eqref{s:besseldensity}, and~\eqref{s:mass} yields
\begin{equation}
 D_m(u)=\sum_j\frac{w_j}{\eta_j}\exp(-\eta_j u)
   +\int_0^\infty \frac{2h\,\rho'_m(k^2+h^2)}{k^2+h^2}
              \exp[-(k^2+h^2)u]\,\dd h .
 \label{s:kernel}
\end{equation}
When discrete rates are present, the lowest rate governs the decay of the excess modal heat flux at long times, even if its contribution to the total flux is small. For conduction, the angular functions reduce to Fourier harmonics (\ref{app:conduction}).

\subsection{Temperature in the ground}\label{sec:ground-field}
Let $M_\eta(\tau)=\int_{[0,\tau]}\exp[-\eta(\tau-\tau')]\,\dd b_m(\tau')$ denote the weighted sum of the increments in $b_m$ up to time $\tau$ for a decay rate $\eta$. For $k>0$, Equation~\eqref{s:duhamel} gives
\begin{equation}
 u_m(r,\tau)=H_m(r)b_m(\tau)
   -\int_{(0,\infty)}\phi_\eta(r)\,M_\eta(\tau)\,\frac{\dd\rho_m(\eta)}{\eta}.
 \label{s:field}
\end{equation}
In the continuous spectrum, $\phi_\eta$ is the regular combination of outgoing solutions given in Section~\ref{s:continuum}. For a discrete rate, it is $S_\ell(r;\kappa_j)/\partial_rS_\ell(1;\kappa_j)$. At $r=1$, the integral vanishes, and taking the negative radial derivative there gives Equation~\eqref{s:flux}. The same $M_\eta$ thus gives the wall heat flux and the ground temperature at any $r>1$, without prescribing a far-field radius.

For $\Pe=0$, the transient temperature distribution for $m=0$ and $|m|=1$ is obtained directly from Equations~\eqref{x:interval} and~\eqref{x:pair}, without requiring a square-integrable steady-state solution (\ref{app:conduction}). When the velocity changes, the ground temperature distribution provides the initial condition for the following interval.

\section{Transfer of the ground temperature between flow intervals}\label{sec:transfer}
When the velocity changes, the ground temperature at each point remains continuous. The temperature distribution at the end of one interval is therefore expressed in terms of the modes of the following interval.

The wall heat flux on the new interval is obtained by superposition of two contributions: (i) that of the initial ground temperature (superscript $i$), with zero temperature rise imposed at the wall, and (ii) that of the subsequent wall temperature history (superscript $b$), for initially undisturbed ground (Equation~\eqref{s:flux}).

\subsection{Projection onto the modes of the new flow}
Let $\tau_*$ denote the time of the change, and $(\Pe_-,\gamma_-)$ and $(\Pe_+,\gamma_+)$ the regional Péclet numbers and flow angles immediately before and after the change, respectively. In addition, let $k_\pm=\Pe_\pm/2$, $\delta=\gamma_+-\gamma_-$, and $\theta_*(r,\varphi)=\theta_s(r,\varphi,\tau_*)$ in coordinates fixed to the borehole. The angles $\vartheta$ and $\vartheta+\delta$ locate the same point relative to the new and previous flow directions, respectively.

\begin{proposition}\label{pr:transfer}
For bounded wall temperature and finite-duration heating from initially undisturbed ground, the transformed initial field on the new interval is
\begin{align}
 v_{*,+}(r,\vartheta)
 &=\exp[-k_+\Phi(r,\vartheta)]\theta_*(r,\vartheta+\gamma_+) \nonumber\\
 &=\exp\!\left[k_-\Phi(r,\vartheta+\delta)-k_+\Phi(r,\vartheta)\right]
       v_-(r,\vartheta+\delta,\tau_*^-).
 \label{x:transfer}
\end{align}
At the new speed, $A_{m,+}$, $\phi_{m,+,\eta}$, and $\rho_{m,+}$ are normalized as in Sections~\ref{sec:multipole} and~\ref{sec:spectrum}. The initial radial amplitude $u_{m,*}$ and its spectral coefficient $\widehat u_{m,*}$ are obtained by projection in angle and radius, respectively,
\begin{align}
 u_{m,*}(r)&=\langle A_{m,+},v_{*,+}(r,\cdot)\rangle_\vartheta, \nonumber\\
 \widehat u_{m,*}(\eta)&=\int_1^\infty
      \phi_{m,+,\eta}(r)\,u_{m,*}(r)\,r\,\dd r .
 \label{x:projection}
\end{align}
For a dimensionless time $u=\tau-\tau_*>0$ after the change, the contribution of this initial temperature distribution to the transformed wall heat flux of mode $m$ is
\begin{equation}
 q^{\,i}_{m,+}(u)=-\int_{(0,\infty)}
       \exp(-\eta u)\widehat u_{m,*}(\eta)\,\dd\rho_{m,+}(\eta).
 \label{x:inherited}
\end{equation}
The integration includes the continuous spectrum and any discrete rates.
\end{proposition}

The proof is given in \ref{app:proof-transfer}. When only the speed changes, the multiplier in Equation~\eqref{x:transfer} is $\exp[(k_--k_+)\Phi]$. When the flow is reversed at constant speed, $k_-=k_+=k$, $\delta=\pi$, and the multiplier is $\exp[-2k\Phi]$. The decay rates then remain unchanged, whereas the initial temperature distribution is projected onto the modes of the reversed flow. When the groundwater comes to rest ($k_+=0$), $v_{*,+}(r,\vartheta)=\theta_*(r,\vartheta+\gamma_+)$ and the angular modes are Fourier harmonics.

\subsection{Wall heat flux after the change in velocity}
On the new interval, let $b_{m,+}(u)=\langle A_{m,+},\exp(-2k_+\cos\vartheta)\,w(\vartheta+\gamma_+,\tau_*+u)\rangle_\vartheta$. Extending $b_{m,+}$ by zero to $u<0$ and using Equation~\eqref{s:flux}, the wall heat flux is
\begin{align}
 q_w(\vartheta+\gamma_+,\tau_*+u)
 &=\exp(2k_+\cos\vartheta)
       \sum_m A_{m,+}(\vartheta)\big[q^{\,i}_{m,+}(u)+q^{\,b}_{m,+}(u)\big],
       \nonumber\\
 q^{\,b}_{m,+}(u)
 &=Z_{0m,+}b_{m,+}(u)+
   \int_{[0,u]}D_{m,+}(u-u')\,\dd b_{m,+}(u').
 \label{x:coupledflux}
\end{align}
The integral includes the initial value $b_{m,+}(0^+)$. For a continuous wall temperature, $b_{m,+}(0^+)=u_{m,*}(1)$. The wall amplitude changes from $u_{m,*}(1)$ to zero in the first problem and from zero to $b_{m,+}(0^+)$ in the second, and the singular terms in the heat flux due to these opposite jumps cancel. The resulting heat flux enters Equation~\eqref{m:system}. Without groundwater flow, the wall response is evaluated using the conduction limit in \ref{app:conduction}.

For the same subsequent velocity and wall temperature history, the wall heat flux at all angles and times determines the initial ground temperature uniquely (\ref{app:unique}). In contrast, nearly equal return fluid temperatures at the instant of reversal can be followed by appreciably different responses, as shown in Section~\ref{sec:late}.

\subsection{Evolution of the modal coefficients}
The wall heat flux during an interval and the ground temperature at its end are obtained from the same coefficients. With the subscript $+$ omitted, the spectral coefficient of mode $m$ is defined as
\begin{equation}
 C_m(\eta,u)=\int_1^\infty\phi_\eta(r)\,u_m(r,\tau_*+u)\,r\,\dd r .
 \label{x:state}
\end{equation}
Multiplying Equation~\eqref{m:radial} by $r\phi_\eta$ and integrating by parts gives
\begin{equation}
 \frac{\partial C_m}{\partial u}+\eta C_m=b_m(u),\qquad
 C_m(\eta,0)=\widehat u_{m,*}(\eta).
 \label{x:rate}
\end{equation}
The boundary term at the borehole wall is $b_m$, since $\phi_\eta(1)=0$ and $\phi_\eta'(1)=1$. The term at infinity vanishes for a finite heating time. Integration of Equation~\eqref{x:rate} gives
\begin{equation}
 C_m(\eta,u)=\exp(-\eta u)\widehat u_{m,*}(\eta)
             +\int_0^u\exp[-\eta(u-u')] b_m(u')\,\dd u' .
 \label{x:interval}
\end{equation}
The first term depends on the initial ground temperature and the second on the subsequent wall temperature. For the wall heat flux, let $M_\eta(u)=b_m(u)-\eta C_m(\eta,u)$. Integration by parts in Equation~\eqref{x:interval} yields
\begin{equation}
 M_\eta(u)=\exp(-\eta u)\big[b_m(0^+)-\eta\widehat u_{m,*}(\eta)\big]
       +\int_{(0,u]}\exp[-\eta(u-u')]\,\dd b_m(u').
 \label{x:combined}
\end{equation}
Spectral inversion in the ground and substitution into Equation~\eqref{x:coupledflux} at the wall give
\begin{equation}
 \begin{aligned}
 u_m(r,\tau_*+u)&=\int_{(0,\infty)}\phi_\eta(r) C_m(\eta,u)\,\dd\rho_m(\eta),\qquad r>1,\\
 q_m(\tau_*+u)&=Z_{0m}b_m(u)+\int_{(0,\infty)}
       [b_m(u)-\eta C_m(\eta,u)]\,\frac{\dd\rho_m(\eta)}{\eta}.
 \end{aligned}
 \label{x:pair}
\end{equation}
The first expansion holds in $L^2((1,\infty),r\,\dd r)$. Since $\phi_\eta(1)=0$, the wall temperature is imposed separately. In the second expression, the subtraction is performed before integration, thereby combining the two contributions in Equation~\eqref{x:coupledflux} at each decay rate.

For initially undisturbed ground, $\widehat u_{m,*}=0$, and the wall heat flux reduces to Equation~\eqref{s:flux}. The grout potentials in Equation~\eqref{m:layer} retain the complete history of heat exchange. A change in load alone modifies the right-hand side of Equation~\eqref{p:circuit} and hence $b_m$ in Equation~\eqref{x:interval}. At unchanged velocity, $C_m$ is continued without a new projection.

For a fixed flow direction, the redistribution of previously stored heat can also depend on the order in which the groundwater speeds are applied (\ref{app:order}).

\subsection{Approximation of a prescribed velocity history}\label{sec:continuous}
For a gradual change in hydraulic gradient, the mean velocity over each interval of length $\Delta_i$ is used in Equation~\eqref{x:transfer}. Averaging $\mathbf p$ preserves the regional displacement over each interval, including its sign during reversal. The error in temperature due to this approximation is bounded as follows.

\begin{proposition}\label{pr:gradual}
Consider a single U-tube subjected to the same line load and circulating-fluid capacity rate in two calculations with bounded regional velocities $\mathbf p$ and $\mathbf p_{\Delta}$. The subscript $\Delta$ identifies the solution for the second velocity history. Assume identical initial temperatures at $\tau_0$ and finite-energy solutions with square-integrable temperature gradients on $[\tau_0,T]$. Let $e_i=\theta_{i,\Delta}-\theta_i$ and let $\|\cdot\|_i$ denote the spatial $L^2$ norm in material $i$. Then,
\begin{equation}
 \frac{\lambda}{d}\|e_g(T)\|_g^2+\|e_s(T)\|_s^2
 \le 4\int_{\tau_0}^T|\mathbf p_{\Delta}-\mathbf p|^2\,\|\theta_s\|_s^2\,\dd\tau .
 \label{x:bound}
\end{equation}
For a Lipschitz continuous velocity approximated by its mean on intervals of maximum length $\Delta$, the temperature error in the energy norm and the root mean square (RMS) error in each fluid temperature are $O(\Delta)$ on a fixed time interval.
\end{proposition}

For parallel U-tubes, the return temperatures can differ between branches. The individual pipe heat transfer rates give a sufficient condition for the same estimate.

\begin{corollary}\label{cor:parallel}
Under the hypotheses of Proposition~\ref{pr:gradual} on the velocity, load, and initial data, Equation~\eqref{x:bound} and the temperature convergence rates hold for parallel U-tubes with fixed capacity-rate fractions if $\chi g_{s_b}\le4f_b$ for each branch $b$.
\end{corollary}

The proofs are given in \ref{app:proof-gradual}. These estimates apply to the approximation of the velocity history. They give no pointwise bound on the wall heat flux or estimate of the angular truncation and quadrature errors.

\section{Numerical evaluation}\label{sec:verify}
Equation~\eqref{x:interval} gives $C_m$ analytically for a prescribed wall temperature. For a prescribed load, the wall temperature is determined at each time step by solving the boundary equations together with the fluid energy balances. The method is semi-analytical since the angular expansions are truncated, the spectral integrals and projections are evaluated numerically, and the boundary equations are discretized in time.

\subsection{Time integration of the boundary equations}
Truncation at angular order $M$ gives $2M+1$ real coefficients per circle in the grout. The vector $\boldsymbol\sigma^{(j)}$ of the density coefficients on all circles is assumed constant over the time step $(\tau_{j-1},\tau_j]$. Integrating the temperature and radial derivative kernels from $u=\tau_n-\tau_j$ to $u=\tau_n-\tau_{j-1}$ gives the matrices $\mathsf S^{(n,j)}$ and $\mathsf D^{(n,j)}$, respectively. At time $\tau_n$, the temperatures and radial derivatives on the grout side of the circles are
\begin{equation}
 \mathbf t_n=\sum_{j=1}^{n}\mathsf S^{(n,j)}\boldsymbol\sigma^{(j)},\qquad
 \mathbf g_n=\sum_{j=1}^{n}\mathsf D^{(n,j)}\boldsymbol\sigma^{(j)}.
 \label{n:panel}
\end{equation}
When the source and observation points lie on the same circle, Gauss quadrature in $\sqrt{u}$ accounts for the integrable singularity in Equation~\eqref{m:harmonic}. For distinct circles, the time integral is a difference of two exponential integrals (\ref{app:panel}).

In the ground, let $b_{m,n}=b_m(\tau_n-\tau_*)$ and $M_{\eta,n}=M_\eta(\tau_n-\tau_*)$ at time $\tau_n$ on the current flow interval. For a linear variation of the wall amplitude $b_m$ over $\Delta\tau=\tau_n-\tau_{n-1}$, exact integration of Equation~\eqref{x:combined} yields
\begin{equation}
 M_{\eta,n}=\exp(-\eta\Delta\tau)M_{\eta,n-1}
       +\frac{1-\exp(-\eta\Delta\tau)}{\eta\Delta\tau}
                         (b_{m,n}-b_{m,n-1}).
 \label{n:exp}
\end{equation}
At the beginning of each flow interval, $M_\eta(0^+)$ is $b_m(0^+)-\eta\widehat u_{m,*}(\eta)$. Equations~\eqref{x:pair} and~\eqref{n:exp} express the heat flux in terms of the current wall temperature and the known coefficients at $\tau_{n-1}$. After elimination of the fluid temperatures (Equation~\eqref{a:elimination}), substitution of Equation~\eqref{n:panel} into Equation~\eqref{m:system} gives a linear system for $\boldsymbol\sigma^{(n)}$. The fluid temperatures are then recovered from the mean pipe wall temperatures.

\subsection{Spectral evaluation on successive flow intervals}\label{sec:speed-eval}
For the wall temperature contribution in Equation~\eqref{x:coupledflux}, the sum and integral in Equation~\eqref{s:kernel} are evaluated directly. The outgoing or decaying radial solution is continued from its far-field expansion to the wall using local Taylor series, thereby avoiding a prescribed temperature at a finite radius. Direct summation of the Bessel products in Equation~\eqref{s:bessel} verifies this calculation. The regular radial function can also be evaluated from its initial data at the wall.

For the initial ground temperature, the projection in Equation~\eqref{x:projection} involves oscillatory radial functions. The contribution is therefore evaluated along a path in the complex plane on which the integrand decays exponentially with distance. The path includes both the discrete rates and the continuous spectrum, and gives the same temperature and heat flux as the spectral expansion (\ref{app:contour}).

\subsection{Reference solutions}
Inversion of the Laplace-domain solution of Prieto~\cite{laplace} was used only to verify Equation~\eqref{s:flux} at prescribed wall temperature and constant groundwater velocity (\ref{app:wallcheck}).

For the complete GHE, the method is verified against independent FE solutions. The load was applied at the pipes, and the wall temperature and heat flux were calculated in the time domain. The FE solutions used continuous linear elements on fitted triangular meshes. A piecewise linear streamfunction gave a divergence-free velocity in each element. Temperature was continuous at the wall, and the weak formulation imposed flux continuity. Equation~\eqref{p:circuit} used the pipe wall temperatures obtained by FE.

Both solutions were sampled at the same points and times. Let $\boldsymbol\theta$ contain the dimensionless temperature rises in a region $\Omega$ of the grout or ground. For a dimensionless temperature rise $F$ sampled at $J$ times $\tau_j$, the relative field error (\%) and RMS error are
\begin{equation}
 e_\Omega=100\frac{\|\boldsymbol\theta-\boldsymbol\theta_{\rm FE}\|_2}
                         {\|\boldsymbol\theta_{\rm FE}\|_2},\qquad
 E_F=\left[\frac1J\sum_{j=1}^{J}
        (F(\tau_j)-F_{\rm FE}(\tau_j))^2\right]^{1/2}.
 \label{v:err}
\end{equation}
The RMS errors in $S$ and the circumferential mean of $w$ are $E_S$ and $E_w$, respectively. The time-weighted relative error (\%) in a history $z$ over an interval $I$ is
\begin{equation}
 e_{I}(z)=100\left[
 \frac{\int_I\|z-z_{\rm FE}\|_{\rm rms}^2\,\dd\tau}
      {\int_I\|z_{\rm FE}\|_{\rm rms}^2\,\dd\tau}\right]^{1/2}.
 \label{v:history}
\end{equation}
The norm is the absolute value for return temperature and the RMS over 96 equally spaced angles fixed to the borehole for wall heat flux. Trapezoidal integration used the one-sided fluid temperatures at load changes.

Each method was compared with its own refined solution (\ref{app:panel}). At unchanged velocity, projection was checked against uninterrupted time integration.

\subsection{Exchanger configurations}
Table~\ref{t:cases} presents the pipe configurations. Unless otherwise specified, the load was 40~W/m ($\hat q=1$) over $0\le\tau\le100$ (6.51~days). For $k_s=2.4$~W/(m\,K), $k_g$ was 3.00 and 1.68~W/(m\,K) for the single and parallel U-tubes, respectively.
\begin{table}[!htbp]\centering\small
\caption{Pipe configurations. Coordinates and radii are normalized by $R_b$. Equation~\eqref{p:pipe} defines the Robin length $\beta_j$.}\label{t:cases}
\par\vspace{4pt}
\begin{tabular*}{.89\linewidth}{@{\extracolsep{\fill}}lcrrrrl@{}}\toprule
Layout & Pipe $j$ & $x_j$ & $y_j$ & $a_j$ & $\beta_j$ & Connection\\\midrule
Single U &1&$-0.52$&$-0.18$&0.19&0.16&Supply\\
 &2&0.29&0.41&0.13&0.21&Return\\[2pt]
Parallel U &1&$-0.54$&$-0.22$&0.15&0.12&Supply A\\
 &2&$-0.35$&0.47&0.13&0.18&Supply B\\
 &3&0.52&0.25&0.17&0.14&Return A\\
 &4&0.33&$-0.51$&0.12&0.16&Return B\\\bottomrule
\end{tabular*}\\[3pt]
\begin{minipage}{.89\linewidth}\footnotesize
For the single U-tube, $(\lambda,d,\chi)=(1.25,0.65,0.10)$. For parallel U-tubes, $(\lambda,d,\chi)=(0.70,0.85,0.12)$ and $(f_A,f_B)=(0.35,0.65)$. With $R_b=75$~mm, $\alpha_s=10^{-6}$~m$^2$/s, $k_s=2.4$~W/(m\,K), $c_w=4.18$~MJ/(m$^3$\,K), and $q'_0=40$~W/m, one diffusion time is 1.5625~h and $\Pe=1$ corresponds to a Darcy flux of 0.66~m/day. Fluid temperature rises $F_j$ are dimensionless. Differences between return temperatures are given in kelvin using $q'_0/k_s=16.67$~K.
\end{minipage}
\end{table}
\FloatBarrier

\section{Verification of the proposed method}\label{sec:results}
\subsection{Heat transfer at the borehole wall}\label{sec:walltests}
To verify the spectral representation of the wall heat flux, the transformed wall temperature was first prescribed as the lowest even Mathieu function $A_0(\vartheta)$ in Equation~\eqref{m:angular}. Its amplitude $b_0$ was increased from zero to unity at $\tau=0$ and maintained constant thereafter.

\begin{figure}[!htb]\centering
\includegraphics[trim={4.000000bp 4.000000bp 3.998622bp 3.999303bp}]{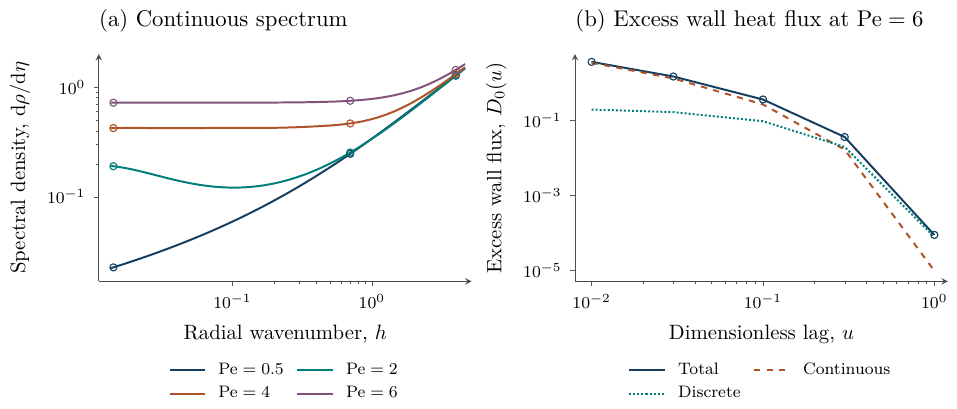}
\caption{Lowest even angular mode. (a) Continuous spectral density from radial continuation (lines) and Bessel products (symbols). (b) Excess heat flux at $\Pe=6$. Circles indicate the Laplace inversion.}\label{f:spectrum}
\end{figure}

Figure~\ref{f:spectrum}(a) compares the spectral densities obtained from Equation~\eqref{s:besseldensity} and by radial continuation. At $\Pe=6$, the lowest discrete decay rate was 7.8065, below the lower limit $k^2=(\Pe/2)^2=9$ of the continuous spectrum (Proposition~\ref{pr:rates}). The discrete contribution thus decreased more slowly than the continuous contribution (Figure~\ref{f:spectrum}(b)). At $u=0.3$, it accounted for 54.1\% of the excess over the steady-state heat flux but only 0.71\% of the total modal flux.

In a second test, a uniform unit step was prescribed in the physical wall temperature $w$ at $\Pe=2$. At $\tau=0.1$, the heat flux was 2.535 upstream and 1.975 downstream, since heating of groundwater along the wall reduced the downstream temperature gradient. The maximum relative $L^2$ difference from the Laplace inversion was $1.6\times10^{-7}$ over 256 angles and nine times from $\tau=0.01$ to 100.

\subsection{Effect of weak groundwater flow}\label{sec:conducting-pair}
\begin{figure}[!htbp]\centering
\includegraphics[trim={4.000000bp 4.000000bp 3.998447bp 3.999656bp}]{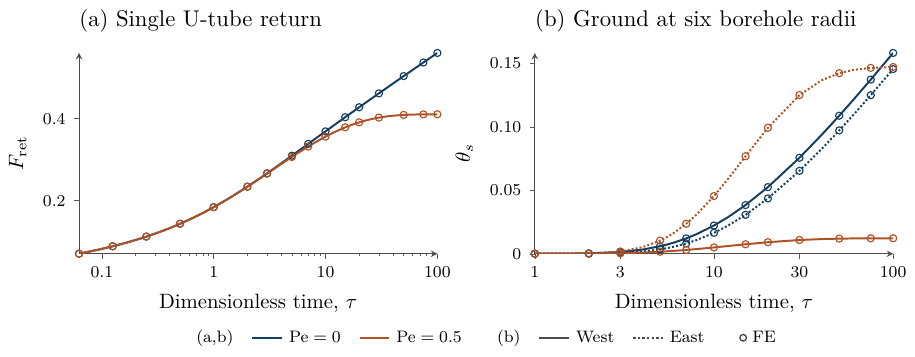}
\caption{Conduction (blue) and eastward flow at $\Pe=0.5$ (orange). (a) Return temperature and (b) ground temperature six radii west and east of the center. Circles indicate FE results.}\label{f:conduct}
\end{figure}

At $\Pe=0$, the angular functions reduce to Fourier harmonics, and Equation~\eqref{a:weber} gives the radial density. Figure~\ref{f:conduct}(a) compares the return temperatures for conduction and eastward flow at $\Pe=0.5$. At $\tau=1$, the difference was less than 0.001~K. The return temperature subsequently increased more rapidly for conduction. For $0\le\tau\le100$, the relative errors (Equation~\eqref{v:history}) were below 0.015\% in return temperature and 0.19\% in wall heat flux for both cases.

Figure~\ref{f:conduct}(b) shows that eastward flow reduced the temperature rise six radii upstream by more than 90\% at $\tau=100$. Downstream, groundwater carried heat to the observation point, and the temperature rise at $\tau=10$ was nearly three times that for conduction. By $\tau=100$, the two downstream temperatures were nearly equal.

\subsection{Heat transfer under steady groundwater flow}\label{sec:fixedlegs}
Table~\ref{t:fluid} presents the RMS errors in the supply temperature ($E_S$) and mean wall temperature ($E_w$). The maximum error $E_{\max}$ was evaluated over the individual legs, since mixing can partly compensate for errors in the branch return temperatures. In each case, it occurred at $\tau=1/16$, when the temperature gradients were concentrated near the pipes. The largest error was 0.013~K at 40~W/m. At early times, refinement of the multipole solution affected the fluid temperatures more than FE refinement (Table~\ref{t:refine}).

\begin{table}[!htb]\centering\small
\caption{Dimensionless errors with respect to FE. RMS errors are given for $\tau=i/16$ ($i=1,\ldots,64$). $E_{\max}$ is the maximum $|F_j-F_{j,\rm FE}|$ over all legs at these times (early) or at $\tau=6,10,20,50,100$ (late).}\label{t:fluid}
\par\vspace{4pt}
\begin{tabular}{@{}lrrrrr@{}}\toprule
Layout & $\Pe$ & $10^4 E_S$ & $10^4 E_w$ & $10^4 E_{\max}$, early & $10^4 E_{\max}$, late\\\midrule
Single U &0.5&1.61&0.37&7.88&3.98\\
Single U &4&1.75&0.55&7.88&4.63\\
Parallel U&2&1.94&1.01&7.58&5.09\\\bottomrule
\end{tabular}
\end{table}

\begin{figure}[!htbp]\centering
\includegraphics[trim={4.000000bp 4.000000bp 3.999011bp 3.999458bp}]{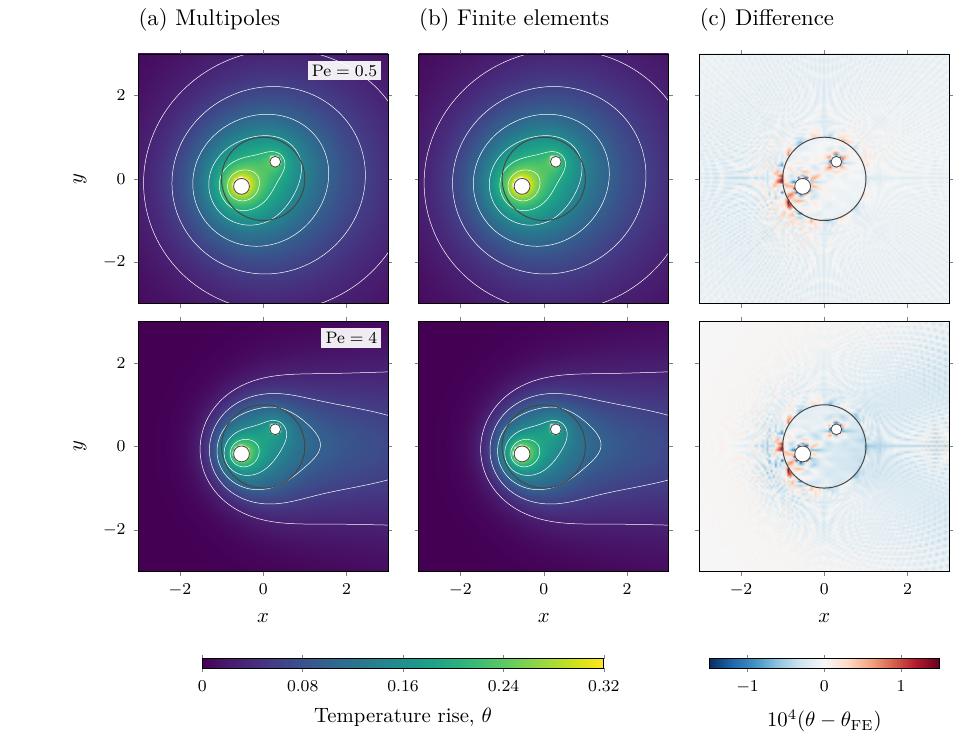}
\caption{Temperature rise at $\tau=4$ for eastward flow. (a) Multipole solution, (b) FE solution, and (c) difference on an enlarged scale. Circles indicate the borehole wall.}\label{f:fields}
\end{figure}

Figure~\ref{f:fields} compares the temperatures at $\tau=4$. For $\Pe=0.5$ and 4, the relative errors in the ground over $[-3,3]^2$ were 0.0189\% and 0.0371\%, below the respective FE refinement differences of 0.0293\% and 0.0518\% (Table~\ref{t:refine}). Both grout errors were below 0.018\%.

At $\tau=4$, the temperature rise two radii downstream was greater for $\Pe=4$ than for $\Pe=0.5$, whereas the order was reversed at $\tau=100$ (not shown). At this time, increasing $\Pe$ from 0.5 to 4 reduced the supply temperature rise from 8.51 to 5.56~K. The higher velocity thus transported heat downstream earlier but limited its accumulation near the borehole.
\FloatBarrier

\section{Influence of the groundwater velocity history}\label{sec:matched}
Table~\ref{t:flows} presents the velocity histories considered for the single U-tube. In all cases, heat injection at 40~W/m started at $\tau=0$, one diffusion time before the onset of groundwater flow, and was maintained thereafter.

\begin{table}[!htbp]\centering\small
\caption{Groundwater velocity histories expressed in terms of $\Pe$ and flow direction.}\label{t:flows}
\par\vspace{4pt}
\begin{minipage}{.86\linewidth}
\begin{tabular*}{\linewidth}{@{\extracolsep{\fill}}lccc@{}}\toprule
Case & $1\le\tau<3$ & $3\le\tau<\tau_*$ & $\tau\ge\tau_*$\\\midrule
Lower speed first ($L$) & 0.25 east & 1 east & 0.5 east\\
Higher speed first ($H$) & 1 east & 0.25 east & 0.5 east\\
Reversal & 0.25 east & 1 east & 1 west\\
$60^\circ$ turn & 0.25 east & 1 east & 0.5 at $60^\circ$\\\bottomrule
\end{tabular*}\par\smallskip
\footnotesize\raggedright
$\Pe=0$ for $0\le\tau<1$. Here $\tau_*=5$. Section~\ref{sec:late} also considers reversals at $\tau_*=20$ and 50.
\end{minipage}
\end{table}

\subsection{Changes in groundwater speed}
\begin{figure}[!htb]\centering
\includegraphics[trim={4.000000bp 4.000000bp 3.999019bp 3.998961bp}]{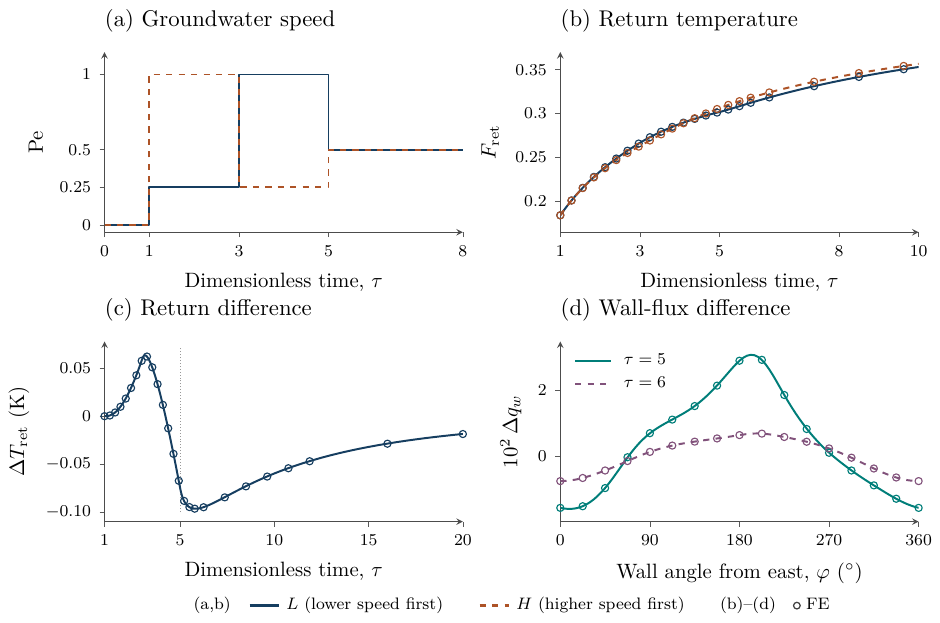}
\caption{Interchanging the groundwater speeds. (a) Histories, (b) return temperatures, and differences ($L$ minus $H$) in (c) return temperature and (d) wall heat flux. The dotted line marks the change to $\Pe=0.5$. Circles indicate FE results.}\label{f:speed}
\end{figure}

Histories $L$ and $H$ differ only in the order of the groundwater speeds and gave the same regional displacement $\int_0^5\Pe(\tau)\,\dd\tau=2.5$ (Figure~\ref{f:speed}(a)). After $\tau=5$, eastward flow continued at $\Pe=0.5$ in both cases. The relative errors over $0\le\tau\le100$ were below 0.015\% in return temperature and 0.19\% in wall heat flux.

The return temperature was initially higher for $L$ than for $H$ (Figure~\ref{f:speed}(b,c)). From $\tau=3$ to 5, the higher speed for $L$ increased the upstream temperature gradient and the wall heat flux. At $\tau=5$, the return temperature was 0.074~K lower for $L$.

Although the difference in wall heat flux decreased after $\tau=5$ (Figure~\ref{f:speed}(d)), the difference in return temperature continued to increase in magnitude. At $\tau=5.844$, both the multipole and FE solutions gave a return temperature 0.097~K lower for $L$. Heat diffusion through the grout thus delayed the fluid response.

To quantify the effect of previously stored heat, the wall heat flux for history $L$ was calculated with and without the contribution of the ground temperature at $\tau=5$ (first term in Equation~\eqref{x:coupledflux}). The same wall temperature history was imposed in both cases following the decrease in speed. At $\tau=5.125$, neglecting the previously stored heat increased the relative RMS error in wall heat flux with respect to FE from 0.194\% to 140.31\% (Table~\ref{t:flux-transfer}).

\begin{figure}[!htb]\centering
\includegraphics[trim={4.000000bp 4.000000bp 3.998825bp 3.999099bp}]{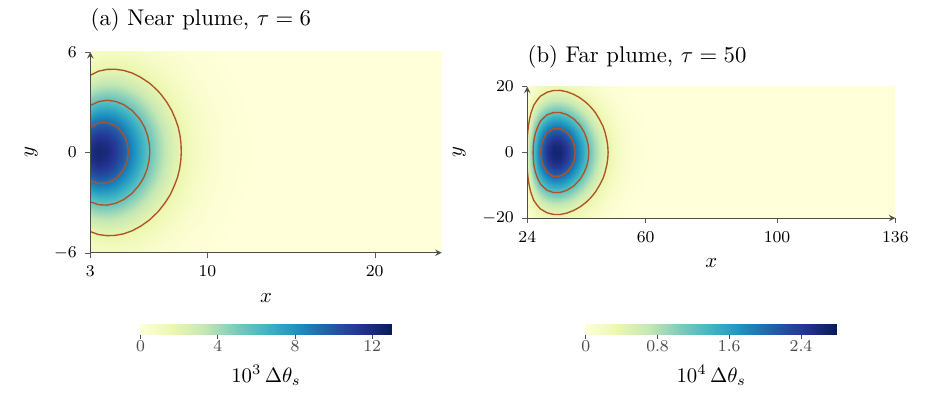}
\caption{Ground temperature difference ($L$ minus $H$). Colors indicate the multipole solution on different scales. FE contours are at 15, 45, and 75\% of the larger maximum in each panel.}\label{f:speedplume}
\end{figure}

Figure~\ref{f:speedplume} shows the plume 3--24 and 24--136 radii downstream, over half-widths of 6 and 20 radii, respectively. At $\tau=6$, the ground was warmer for $L$ despite the lower return temperature, since more heat had accumulated near the borehole before the speed increased.

The maximum $\Delta\theta_s$ was $1.22\times10^{-2}$ in the near plume at $\tau=6$ and $2.67\times10^{-4}$ in the far plume at $\tau=50$. Heat released between $\tau=1$ and 5 traveled different distances for $L$ and $H$ (\ref{app:transfercheck}). Flow deflection also affected its distribution (Equation~\eqref{x:order}).

\subsection{Reversal of groundwater flow}\label{sec:turns}
\begin{figure}[!htbp]\centering
\includegraphics[trim={4.000000bp 4.000000bp 3.998646bp 3.999143bp}]{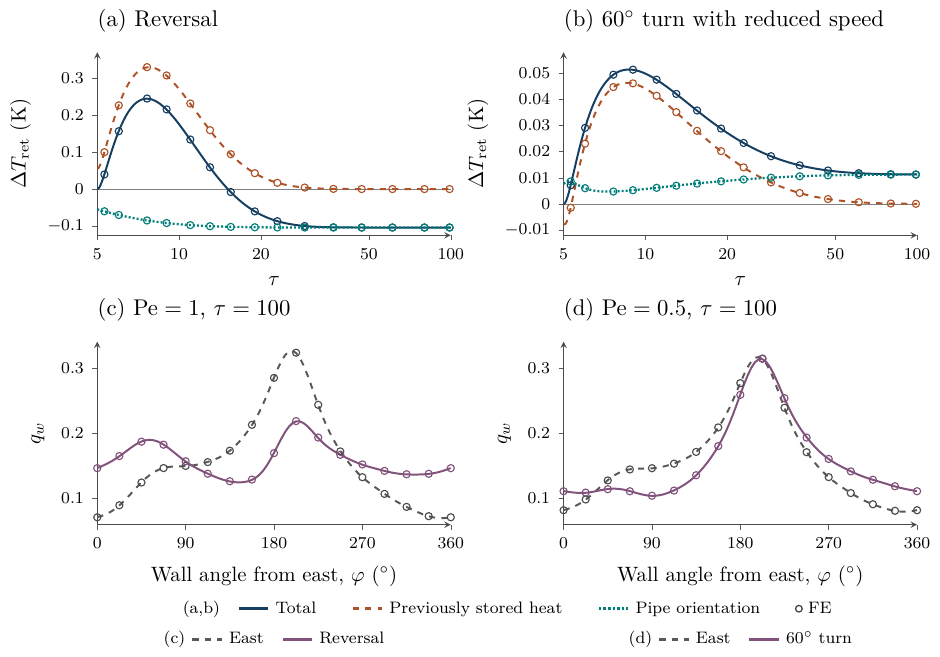}
\caption{Change in return temperature for (a) reversal and (b) a $60^\circ$ turn. (c,d) Wall heat fluxes at $\tau=100$, compared with eastward flow at the same speed. Circles indicate FE results.}\label{f:turnhist}
\end{figure}

Groundwater flow was reversed at $\tau_*=5$ (7.81~h) while heat injection continued. Figure~\ref{f:turnhist}(a) shows that the return temperature initially exceeded that for continued eastward flow but subsequently fell below it.

Reversal carries previously stored heat back toward the borehole and changes the orientation of the pipes relative to the flow. To separate these effects, three calculations were performed for the same speed history, with $\Pe=1$ after $\tau_*=5$.

\begin{samepage}
Let $F_{\rm rev}$, $F_{\rm cont}$, and $F_{\rm dir}$ denote the return temperatures for reversal, continued eastward flow, and westward flow from $\tau=1$, respectively. For $\tau\ge\tau_*$,
\begin{equation}
 F_{\rm rev}-F_{\rm cont}=
 \underbrace{(F_{\rm rev}-F_{\rm dir})}_{\text{Previously stored heat}}
 +\underbrace{(F_{\rm dir}-F_{\rm cont})}_{\text{Pipe orientation}} .
 \label{r:split}
\end{equation}
\end{samepage}
For $F_{\rm rev}$ and $F_{\rm dir}$, the velocities are identical after $\tau_*$. The first difference thus results from the temperatures in the grout and ground at reversal. The second compares opposite flow directions for the same pipes. Morrison and Griffiths~\cite{morrison1981} considered an isothermal body in opposite flows. Here, the wall temperature varies with angle and time.

At $\tau=7.625$, previously stored heat increased the return temperature by 0.329~K, whereas the orientation of the pipes relative to the flow reduced it by 0.085~K. The resulting maximum increase was 0.244~K (0.245~K from FE). As the effect of previously stored heat decreased, that of pipe orientation became predominant. At $\tau=100$, the return temperature was 0.104~K lower than for continued eastward flow. The change in sign was also obtained for two equal pipes aligned with the flow (\ref{app:transfercheck}).

\begin{figure}[!htbp]\centering
\includegraphics[trim={4.000000bp 4.000000bp 3.998737bp 3.999445bp}]{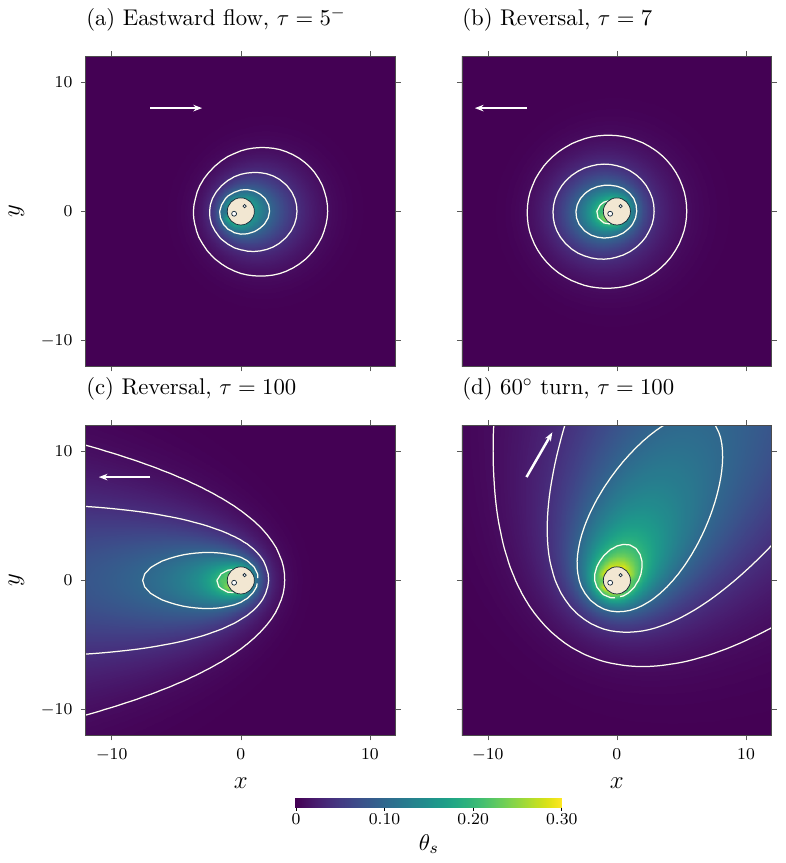}
\caption{Ground temperatures (a) before the change in direction, (b,c) after reversal, and (d) after a $60^\circ$ turn. White curves give FE isotherms at $\theta_s=0.01$, 0.04, 0.10, and 0.20. Arrows indicate flow direction.}\label{f:turnplume}
\end{figure}

Figure~\ref{f:turnhist}(c) shows that reversal reduced the heat flux on the west side of the borehole, since groundwater reaching this side had already been heated along the wall. The two local maxima at $\tau=100$ occurred near the angular positions of the supply and return pipes. At $\tau=7$, the plume already extended westward while the ground east of the borehole was still warm (Figure~\ref{f:turnplume}(a--c)).

\subsection{Simultaneous changes in speed and direction}
Reversal at constant speed leaves the radial decay rates unchanged. To verify Proposition~\ref{pr:transfer} when these rates also change, the flow was turned counterclockwise by $60^\circ$ at $\tau=5$ and $\Pe$ was reduced from 1 to 0.5. In Equation~\eqref{r:split}, the return temperature for the turn replaces $F_{\rm rev}$. The same speed reduction was applied to $F_{\rm cont}$ and $F_{\rm dir}$, with flow maintained eastward and at $60^\circ$, respectively, from $\tau=1$.

Figure~\ref{f:turnhist}(b) shows that, in contrast to the complete reversal, both contributions were positive at the maximum. At $\tau=8.75$, the multipole and FE solutions gave an increase of 0.051~K. The wall heat flux was redistributed as the plume turned northeast (Figures~\ref{f:turnhist}(d) and~\ref{f:turnplume}(d)). By $\tau=100$, the difference was due almost entirely to pipe orientation.

\section{Influence of previously stored heat}\label{sec:late}
\subsection{Duration of heat injection before reversal}
The period of eastward flow at $\Pe=1$ was extended to $\tau_*=20$ and 50 (Table~\ref{t:flows}). Heat was thus injected at 40~W/m for 31.25 and 78.13~h, respectively, before reversal and at the same rate thereafter.

\begin{figure}[!htbp]\centering
\includegraphics[trim={4.000000bp 4.000000bp 3.999013bp 3.998757bp}]{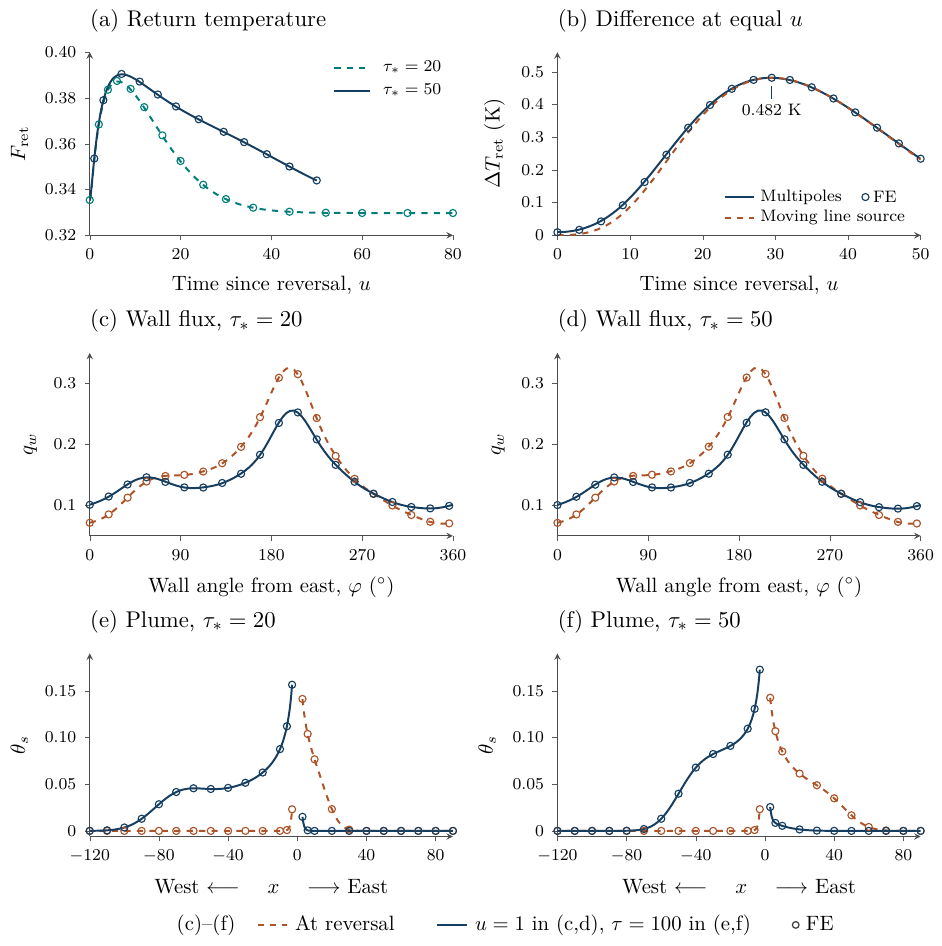}
\caption{Reversal at $\Pe=1$. (a) Return temperatures and (b) their difference ($\tau_*=50$ minus 20) at equal $u$. (c,d) Wall heat flux at reversal and at $u=1$. (e,f) Ground temperature along $y=0$ at reversal and at $\tau=100$ ($u=80$ and 50, respectively). Circles indicate FE results.}\label{f:late}
\end{figure}

Figure~\ref{f:late}(a,b) compares the return temperatures for the two heating periods at equal times $u=\tau-\tau_*$ after reversal. At reversal, the return temperatures differed by only 0.011~K. With the longer heating period as reference, the relative $L^2$ difference in wall heat flux was 0.14\% (Figure~\ref{f:late}(c,d)). In contrast, the difference in ground temperature was more pronounced farther downstream. At 40 borehole radii east of the center, the temperature rise was less than 0.001~K after 31.25~h of injection and 0.58~K after 78.13~h (Figure~\ref{f:late}(e,f)).

As groundwater carried this heat back toward the borehole, the difference between the return temperatures increased even after both had started to decrease. After 46.1~h of reversed flow ($u=29.5$), the multipole and FE solutions both gave a difference of 0.482~K. This difference represented 7.9\% of the 6.09~K return temperature rise for the longer heating period. When eastward flow was maintained, the difference at the same elapsed time was less than 0.0002~K.

For $\tau_*=50$, integration to 26 and 112 borehole radii gave the same maximum $F_{\rm ret}$ to five significant digits (0.39034, Table~\ref{t:late-cutoff}). However, heat stored beyond 26 radii reached the borehole later and increased the return temperature at $\tau=100$ by 0.23~K.

\subsection{Comparison with the moving line source}\label{sec:line}
Figure~\ref{f:late}(b) shows that the multipole and moving line source solutions give nearly the same difference in return temperature between the two heating periods at $u=29.5$. To examine each heating period separately, the return temperature following reversal was compared with that for continued eastward flow. For a centered moving line source~\cite{diao2004,soltan2024} at fixed load and circulating-fluid capacity rate, reversal does not change the drop across a constant borehole resistance~\cite{hellstrom1991} or the difference between the mean and return temperatures. The return and mean wall temperatures thus change by the same amount.

At reversal, a heat increment of dimensionless age $s$ has traveled $X(s)=\int_{\tau_*-s}^{\tau_*}\Pe(\tau')\,\dd\tau'$ eastward. At age $A=u+s$, the displacement is $X(s)\pm u$ for continued ($+$) and reversed ($-$) flow at $\Pe=1$. Averaging the translated heat kernel over $r=1$ gives the contribution of heat injected before reversal,
\begin{equation}
 L_{\tau_*}^{\pm}(u)=\frac{q'_0}{k_s}\int_0^{\tau_*} K(u+s,|X(s)\pm u|)\,\dd s,\qquad
 K(A,z)=\frac{\exp[-(1+z^2)/(4A)]}{4\pi A}I_0\!\left(\frac{z}{2A}\right),
 \label{r:mean-line}
\end{equation}
where $z$ is the displacement magnitude. Heat injected after reversal gives the same mean for either direction. Thus, $\Delta T_{\rm ret}=L_{\tau_*}^{-}-L_{\tau_*}^{+}$ (K). For the moving line source, this change is never negative when $u\ge1/4$ (\ref{app:sign}).

\begin{figure}[!htbp]\centering
\includegraphics[trim={4.000000bp 4.000000bp 3.999042bp 3.999428bp}]{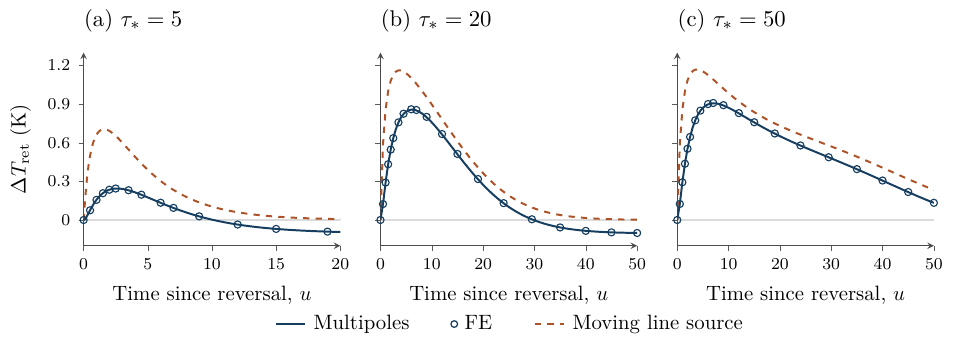}
\caption{Change in return temperature relative to continued eastward flow for (a) $\tau_*=5$, (b) $\tau_*=20$, and (c) $\tau_*=50$. Panel (a) gives the total change in Figure~\ref{f:turnhist}(a).}\label{f:line}
\end{figure}

For $\tau_*=5$, the maximum increase was 0.705~K for the moving line source and 0.244~K for the multipole solution (Figure~\ref{f:line}(a)). For the centered line source, symmetry gives $F_{\rm dir}=F_{\rm cont}$ in Equation~\eqref{r:split}. The effect of pipe orientation is thus absent, and the line source cannot reproduce the subsequent decrease below the temperature for continued eastward flow.

At $u=29.5$, both the multipole and FE solutions gave increases of 0.005 and 0.487~K for $\tau_*=20$ and 50, respectively (Figure~\ref{f:line}(b,c)). The moving line source gave 0.097 and 0.579~K, respectively, and thus overestimated each increase by approximately 0.092~K. These errors nearly canceled when the increases were subtracted. Since the return temperatures for continued eastward flow were nearly equal, both methods gave a difference of approximately 0.482~K between the two heating periods (Figure~\ref{f:late}(b)).

\section{Gradual reversal, variable loads, and parallel U-tubes}\label{sec:applications}
\subsection{Gradual reversal of groundwater flow}\label{sec:gradual}
\begin{figure}[!htbp]\centering
\includegraphics[trim={4.000000bp 4.000000bp 3.998584bp 3.999553bp}]{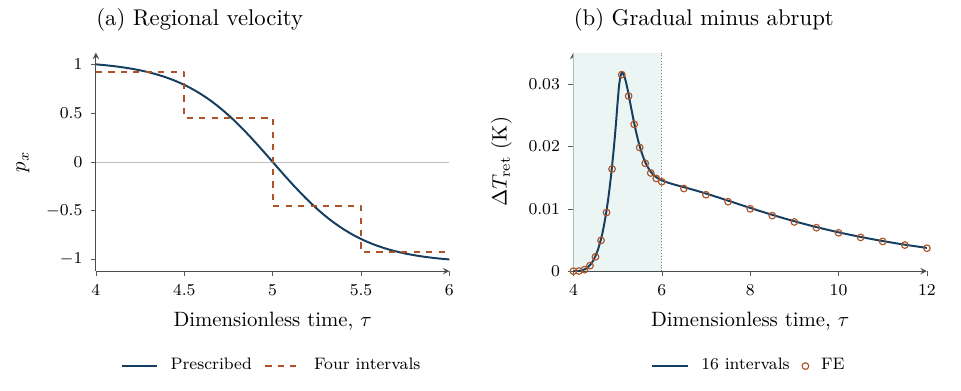}
\caption{Gradual reversal. (a) Prescribed velocity and interval means for four intervals. (b) Return temperature difference for 16 intervals relative to abrupt reversal. Shading indicates the transition period.}\label{f:gradual}
\end{figure}

The abrupt reversal in Section~\ref{sec:turns} was replaced by a gradual reversal over $4\le\tau\le6$ (3.125~h) with regional velocity
\begin{equation}
 p_x(\tau)=-\frac{\tanh[2(\tau-5)]}{\tanh 2},\qquad p_y(\tau)=0 .
 \label{r:ramp}
\end{equation}
Both histories gave zero net displacement during reversal and identical velocities outside this interval. The multipole solution used the mean velocity on each of $n$ equal intervals (Figure~\ref{f:gradual}(a)), for which Proposition~\ref{pr:gradual} bounds the RMS error in fluid temperature. The FE solution used the prescribed velocity at the midpoint of each time step.

As the speed decreased, the return temperature exceeded that for abrupt reversal by up to 0.032~K (Figure~\ref{f:gradual}(b)). The difference persisted beyond $\tau=6$, since the two velocity histories had established different ground temperatures. For 16 intervals, the return temperature error during reversal was smaller than the FE refinement difference, whereas the ground temperature error at $\tau=6$ was larger (Table~\ref{t:gradual}).

\subsection{Variable heat loads}\label{sec:signed-load}
\begin{figure}[!htbp]\centering
\includegraphics[trim={4.000000bp 4.000000bp 3.998604bp 3.999228bp}]{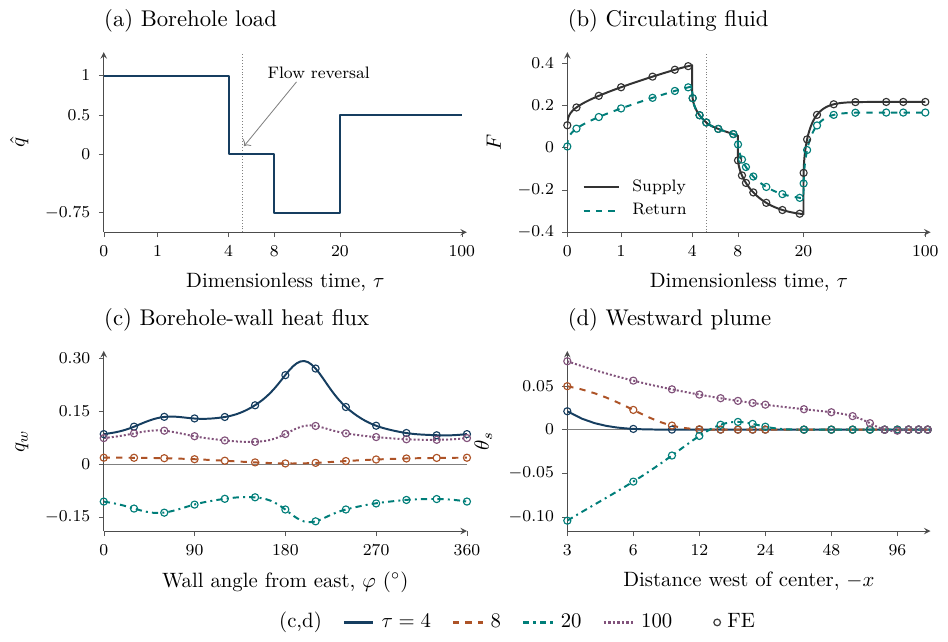}
\caption{Reversal during recovery. (a) Load and (b) fluid temperatures. The time axis is logarithmic in $1+\tau$. (c) Wall heat flux and (d) ground temperature west of the borehole. Circles indicate FE results.}\label{f:signed-load}
\end{figure}

Figure~\ref{f:signed-load}(a) shows a reversal during thermal recovery. Injection at 40~W/m ended at $\tau=4$, and the flow was reversed at $\tau=5$ as in Section~\ref{sec:turns}. Extraction at 30~W/m from $\tau=8$ to 20 was followed by injection at 20~W/m. Each change in load was applied in Equation~\eqref{p:circuit} at constant circulating-fluid capacity rate. The ground temperature was projected onto the new modes only at the changes in groundwater velocity ($\tau=1$, 3, and 5).

The supply and return temperatures were equal during recovery, since the heat load was zero (Figure~\ref{f:signed-load}(b)). However, heat stored in the grout continued to be transferred to the ground. By the end of extraction, heat entered the grout around the entire wall (Figure~\ref{f:signed-load}(c)). The ground temperature was then below its initial value three radii west of the center, whereas the ground was still warmer at 18 radii as a result of the preceding heat injection (Figure~\ref{f:signed-load}(d)).

Table~\ref{t:turns} compares the three histories with changes in direction at $\tau=5$. The variable load gave the largest relative errors in return temperature and wall heat flux.

\begin{table}[!htbp]\centering\small
\caption{Relative errors (\%) for the single U-tube with a change in flow direction at $\tau=5$. Equation~\eqref{v:history} applies to histories over $0\le\tau\le100$ and Equation~\eqref{v:err} to ground temperatures at $\tau=100$. Downstream distances are measured along the final flow direction.}\label{t:turns}
\par\vspace{4pt}
\begin{tabular}{@{}lrrr@{}}\toprule
Quantity & \shortstack[r]{Unit load\\$180^\circ$, $\Pe=1$} & \shortstack[r]{Unit load\\$60^\circ$, $\Pe=0.5$} & \shortstack[r]{Variable load\\$180^\circ$, $\Pe=1$}\\\midrule
Return temperature, full history & 0.0177 & 0.0147 & 0.0520\\
Angular wall flux, full history & 0.1901 & 0.1898 & 0.2167\\
Ground temperature, local window $[-12,12]^2$ & 0.0167 & 0.0111 & 0.0169\\
Ground temperature, near plume & 0.0228 & 0.0111 & 0.0221\\
Ground temperature, far plume & 0.1077 & 0.0452 & 0.1011\\\bottomrule
\end{tabular}
\end{table}

\FloatBarrier
\subsection{Parallel U-tubes}\label{sec:parallel}
For the parallel U-tubes in Table~\ref{t:cases}, reversal at $\tau_*=5$ placed both supply pipes downstream of the return pipes. Branches A and B received 35\% and 65\% of the circulating-fluid capacity rate, respectively. The values of $\chi g_{s_b}$ were 0.66 and 0.38, both below the corresponding limits of 1.40 and 2.60 in Corollary~\ref{cor:parallel}.

\begin{figure}[!htbp]\centering
\includegraphics[trim={4.000000bp 4.000000bp 3.999158bp 3.999605bp}]{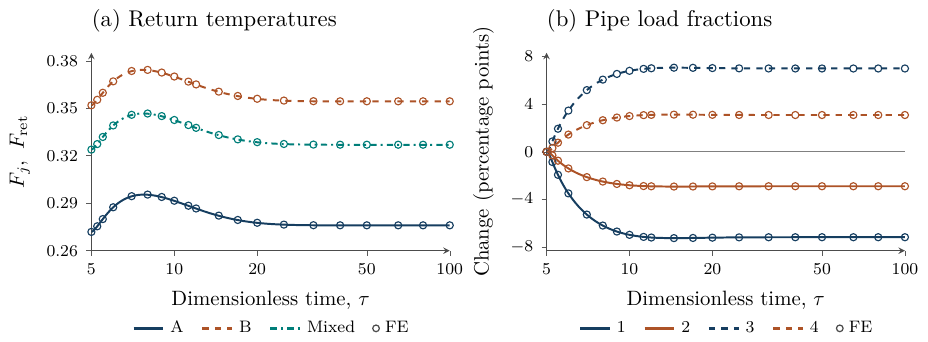}
\caption{Parallel U-tubes. (a) Return temperatures. (b) Changes in load fraction relative to eastward flow for supply (solid) and return (dashed) pipes. Circles indicate FE results.}\label{f:parallel}
\end{figure}

Figure~\ref{f:parallel}(a) shows the return temperatures of the two branches and their flow-weighted mean. The relative errors in both branch return temperatures were below 0.017\% (Equation~\eqref{v:history}). At $\tau=100$, the supply temperature was $S=0.447$, and the return temperatures were 0.276 and 0.354, respectively. The larger supply-to-return temperature difference in branch A compensated for its lower flow rate (Equation~\eqref{p:circuit}), and each branch transferred approximately half the load.

\FloatBarrier
Figure~\ref{f:parallel}(b) shows that reversal mainly redistributed the load within each branch. At $\tau=100$, the load fraction of pipe 1 decreased by 7.17 percentage points relative to eastward flow. The increase at pipe 3 limited the decrease for branch A to 0.19 percentage points.

\section{Conclusions}
A semi-analytical solution was developed for GHEs under changing groundwater velocity by coupling the transient multipoles for $N$ circular pipes to a spectral expansion in the unbounded ground. At each change in velocity, projection of the ground temperature onto the modes of the new flow gives the contribution of previously stored heat to the wall heat flux (Proposition~\ref{pr:transfer}). A change in load alone requires no new projection.

For every $\Pe>0$, the lowest even angular mode has infinitely many discrete decay rates that accumulate at $(\Pe/2)^2$, the lower limit of the continuous spectrum (Proposition~\ref{pr:rates}). Reversal at constant speed leaves the decay rates unchanged. For a single U-tube, averaging a Lipschitz continuous velocity over intervals of maximum length $\Delta$ introduces an RMS error of $O(\Delta)$ in each fluid temperature over a fixed period (Proposition~\ref{pr:gradual}). The bound extends to parallel U-tubes with fixed capacity-rate fractions $f_b$ satisfying $\chi g_{s_b}\le4f_b$ (Corollary~\ref{cor:parallel}).

For the three single U-tube histories in Table~\ref{t:turns}, the time-weighted relative errors with respect to FE were below 0.053\% in return temperature and 0.22\% in wall heat flux. In the parallel circuit, reversal redistributed the load primarily between the pipes of each branch.

When groundwater flow was reversed after 7.81~h of heating, the return temperature initially exceeded that for continued eastward flow. As the contribution of previously stored heat decreased, the reduction in return temperature due to pipe orientation became predominant. The return temperature then fell below that for continued eastward flow. A circumferentially averaged moving line source with constant borehole resistance cannot reproduce this decrease.

After 31.25 and 78.13~h of heat injection at 40~W/m, the return temperatures at reversal differed by only 0.011~K and the wall heat flux distributions by 0.14\% in the relative $L^2$ norm. After 46.1~h of reversed flow, the return temperatures differed by 0.482~K as groundwater carried heat stored farther downstream back toward the borehole. At this time, the moving line source overestimated the increase in return temperature relative to continued eastward flow by approximately 0.092~K for each heating period. These errors nearly canceled when the two increases were subtracted.

\begin{samepage}
The two-dimensional calculations with changes in velocity covered $\Pe\le1$ and $\tau\le100$. The method could be extended to three dimensions by coupling successive cross-sections through an axial fluid energy balance and a finite-length ground response~\cite{prieto3d2022}. For large borefields, the method of equivalent boreholes~\cite{prietoequivalent2021} would have to account for changes in the relative positions of upstream and downstream boreholes.
\par\end{samepage}

\appendix
\setcounter{table}{0}
\section{Normalization of the radial products}\label{app:product}
This appendix presents the derivation of the recurrence in Equation~\eqref{s:rec} and the conduction limit of the spectral density. For spectral parameter $\zeta$, let $p^2=k^2-\zeta$ and $z=\log r$. The radial equation for a stationary eigenfunction $R$ is
\begin{equation}
 R_{zz}=[a_m^\theta+p^2\exp(2z)+k^2\exp(-2z)]R .
 \label{a:radial}
\end{equation}
For the products $B_j=K_{\nu+j+\ell}(pr)I_{\ell-j}(k/r)$ of Prieto~\cite{laplace}, the Bessel recurrences give
\begin{equation}
 (\partial_z^2-p^2r^2-k^2/r^2)B_j
   =(\nu+2j)^2 B_j+kp(B_{j-1}+B_{j+1}).
\end{equation}
Equation~\eqref{a:radial} is recovered by summing the products with the coefficients of Equation~\eqref{s:rec}. With $Q=kp$, the Floquet exponent satisfies $\cos(\pi\nu)=f_I(\pi)$, where $f_I$ is the solution of $f_I''+(a_m^\theta-2Q\cos 2\omega)f_I=0$ in the angular variable $\omega$ with $f_I(0)=1$ and $f_I'(0)=0$~\cite{mathieudlmf}. The minimal coefficients follow from continued fractions. For example,
\begin{equation}
 \frac{c_j}{c_{j-1}}=
 -\frac{Q}{(\nu+2j)^2-a_m^\theta+Q c_{j+1}/c_j},\qquad j\ge1 .
\end{equation}
At static characteristic values, $c_0$ may vanish by parity for integer $\nu$. An offset with $c_\ell\ne0$ is then used. At a Dirichlet eigenvalue, the decaying mode itself vanishes at the wall, and its derivative gives the weight in Equation~\eqref{s:mass}.

\subsection{Conduction limit}\label{app:conduction}
For $k=0$, the angular eigenvalues are $m^2$, and the continuous spectrum starts at zero. In this case, $U$ is proportional to the Hankel function $H^{(1)}_{|m|}(hr)$ and $\eta=h^2$. Its Wronskian gives
\begin{equation}
 \rho_m'(\eta)=
 \frac{2}{\pi^2\big[J_{|m|}(h)^2+Y_{|m|}(h)^2\big]},
 \label{a:weber}
\end{equation}
where $J_m$ and $Y_m$ are the Bessel functions of the first and second kinds, respectively~\cite{dlmf,weberorr}. There are no discrete rates below the continuous spectrum.

The lowest Fourier orders require separate treatment. For unit wall amplitude, the steady-state solution $r^{-|m|}$ has finite radial norm only for $|m|\ge2$. The squared norm diverges logarithmically for $|m|=1$, and no decaying steady-state solution exists for $m=0$. For both orders, the wall flux follows from Equations~\eqref{a:weber} and~\eqref{s:kernel} with the limiting zero-frequency flux $Z_{0m}=|m|$. A square-integrable steady-state solution is thus not required.

\section{Proofs and derivations}\label{app:proofs}
\subsection{Proof of Proposition~\ref{pr:rates}}\label{app:proof-rates}
First, the continuous spectrum is considered. The substitution $y=\sqrt r\,u_m$ gives a half-line Schrödinger potential $k^2+(a_m^\theta-1/4)/r^2+k^2/r^4$. The perturbation of $k^2$ is integrable on $[1,\infty)$. The half-line version of Weidmann's theorem given by Teschl~\cite[Theorem~9.38]{teschl} therefore implies that the spectrum is purely absolutely continuous on $(k^2,\infty)$.

For $a_m^\theta\ge0$, subtracting $k^2\langle f,f\rangle_r$ from Equation~\eqref{s:form} leaves a strictly positive form for every nonzero $f$ in its domain. An eigenvalue at or below the threshold $k^2$ is thus excluded.

For $a_m^\theta<0$, let $z=\log r$ and $f(r)=\widetilde f(z)$. The same difference becomes
\begin{equation}
 \mathcal K_m(f,f)-k^2\langle f,f\rangle_r
   =\int_0^\infty\big[|\widetilde f'|^2+(a_m^\theta+k^2\exp(-2z))|\widetilde f|^2\big]\dd z .
 \label{s:boundform}
\end{equation}
Let $\widetilde f(z)=\sin[\pi(z-z_0)/L]$ on $[z_0,z_0+L]$ and zero elsewhere, with $L>\pi/\sqrt{-a_m^\theta}$. Then, $\int |\widetilde f'|^2\,\dd z=(\pi/L)^2\int |\widetilde f|^2\,\dd z$. For $k^2\exp(-2z_0)<-a_m^\theta-(\pi/L)^2$, the right-hand side of Equation~\eqref{s:boundform} is negative. Infinitely many disjoint intervals satisfy this condition. The min--max principle then gives infinitely many discrete rates below $k^2$, which approach the lower limit of the continuous spectrum. At the threshold, $\widetilde f''=(a_m^\theta+k^2\exp(-2z))\widetilde f$. For $a_m^\theta<0$, nontrivial solutions of this equation oscillate at infinity with nonzero limiting amplitude and are not square integrable.

Finally, for the lowest even mode, the constant angular trial function has a Rayleigh quotient of zero. Since this function is not an eigenfunction for $k>0$, the minimum is strictly negative. The sequence of discrete rates thus exists for every $k>0$.

\subsection{Proof of Proposition~\ref{pr:transfer}}\label{app:proof-transfer}
A finite change in groundwater velocity introduces no instantaneous heat source. Integrating the energy equation in the ground over an interval shrinking to $\tau_*$ therefore establishes continuity of the physical temperature in the energy space. Equation~\eqref{x:transfer} follows by applying the exponential transformation for the new velocity to this temperature.

Although the exponential factor can grow with radius, the product is square integrable at finite time. To show this, let $P=\sup\Pe$, $W=\sup|w|$, and $B=W\exp[-c(r-1)+(c^2+2Pc)\tau]$ for $c>0$. Since $|\nabla\Phi_\gamma|\le2$ for all flow directions, substitution gives $(\partial_\tau-\Delta+\Pe\nabla\Phi_\gamma\cdot\nabla)B\ge0$. As $B(1,\tau)\ge W$ and $B(r,0)\ge0$, the comparison principle implies $|\theta_s|\le B$. Taking $c>|k_+|$ gives $v_{*,+}=O(\exp[-(c-|k_+|)r])$ as $r\to\infty$.

To evaluate the first contribution, a zero temperature rise is imposed at the wall on the new interval. For the initial temperature distribution in Equation~\eqref{x:transfer}, the radial solution for mode $m$ is
\begin{equation}
 u^{\,i}_{m,+}(r,u)=\int_{(0,\infty)}
 \phi_{m,+,\eta}(r)\exp(-\eta u)\widehat u_{m,*}(\eta)\,\dd\rho_{m,+}(\eta).
 \label{x:propagate}
\end{equation}
This is the spectral expansion of $\exp(-uL_{m,+})u_{m,*}$ in $L^2((1,\infty),r\,\dd r)$. For $u>0$, the exponential factor reduces the contribution of the higher decay rates. Taking the negative radial derivative at the wall and using $\phi_{m,+,\eta}'(1)=1$ gives Equation~\eqref{x:inherited}.

\subsection{Proofs of Proposition~\ref{pr:gradual} and Corollary~\ref{cor:parallel}}\label{app:proof-gradual}
First, the fluid temperatures are eliminated from the difference between the two solutions. By Equation~\eqref{p:circuit}, the supply and return temperatures differ by $\chi\hat q$ in both calculations. Their changes are therefore equal to a common value $D$. Since the total heat load is unchanged, Equation~\eqref{p:pipe} yields
\begin{equation}
 \sum_{j=1}^2\frac{\lambda}{\beta_j}\int_{\Gamma_j}(e_g-D)\,\dd\ell=0 .
 \label{x:fluidtrace}
\end{equation}

Then, the difference between the two transport velocities is bounded. Let $\mathbf b(\mathbf p)=\nabla[(1+r^{-2})\mathbf p\cdot\mathbf x]$ denote the local transport velocity, which is divergence free and tangent to the wall. Its radial and tangential components are obtained by multiplying the corresponding regional components by $1-r^{-2}$ and $1+r^{-2}$, respectively. Thus, $\delta\mathbf b=\mathbf b(\mathbf p_{\Delta})-\mathbf b(\mathbf p)$ satisfies $|\delta\mathbf b|\le2|\mathbf p_{\Delta}-\mathbf p|$.

The difference equations are integrated over the grout and the ground after multiplication by $\lambda e_g/d$ and $e_s$, respectively. The wall terms cancel by Equation~\eqref{p:interface}. At the pipes, the outward normal of the grout is $-\mathbf n_j$. Equation~\eqref{x:fluidtrace} allows $e_g$ in the pipe boundary term to be replaced by $e_g-D$. With $\mathcal E(\tau)$ denoting the left-hand side of Equation~\eqref{x:bound} evaluated at time $\tau$, integration by parts gives
\begin{equation}
 \begin{aligned}
 \tfrac12\mathcal E' +\lambda\|\nabla e_g\|_g^2+\|\nabla e_s\|_s^2
 &+\sum_{j=1}^2\frac{\lambda}{\beta_j}\|e_g-D\|_{L^2(\Gamma_j)}^2 \\
 &=\int_{r>1}\theta_s\,\delta\mathbf b\cdot\nabla e_s\,\dd\mathbf x \\
 &\le \tfrac12\|\nabla e_s\|_s^2+2|\mathbf p_{\Delta}-\mathbf p|^2\|\theta_s\|_s^2 .
 \end{aligned}
 \label{x:estimate}
\end{equation}
Integration in time gives Equation~\eqref{x:bound}.

Finally, the order of convergence is obtained. For a Lipschitz constant $L$, averaging $|\mathbf p(\tau')-\mathbf p(\tau)|\le L|\tau'-\tau|$ over the interval containing $\tau$ gives $|\mathbf p_{\Delta}-\mathbf p|\le L\Delta/2$. The same estimate bounds the time integral of $\|\nabla e_g\|_g^2$ by $O(\Delta^2)$. By Equation~\eqref{x:fluidtrace}, $D$ is a weighted mean of the values of $e_g$ on the two pipe walls. Applying the trace inequality and integrating the bounds for both $\|e_g\|_g^2$ and $\|\nabla e_g\|_g^2$ in time gives $\int_{\tau_0}^T|D|^2\,\dd\tau=O(\Delta^2)$.

For the parallel U-tubes in Corollary~\ref{cor:parallel}, let $D_j$ and $P_j$ be the differences in $F_j$ and $Q_j$, respectively, and let $t_b=\chi/f_b$. Then, $\sum_jP_j=0$ and $D_{r_b}=D_{s_b}-t_b(P_{s_b}+P_{r_b})$. The pipe term on the left-hand side of Equation~\eqref{x:estimate} becomes
\begin{align}
 \sum_j\frac{\lambda}{\beta_j}\|e_g-D_j\|_{L^2(\Gamma_j)}^2-\sum_jD_jP_j
 &\ge \sum_j\frac{P_j^2}{g_j}+\sum_b t_b P_{r_b}(P_{s_b}+P_{r_b})\nonumber\\
 &\ge \sum_j\frac{P_j^2}{g_j}-\sum_b\frac{t_b}{4}P_{s_b}^2\ge0 .
 \label{x:branch-bound}
\end{align}
The first inequality follows by averaging over each pipe wall and using the common supply temperature. The second inequality follows by completing the square. After elimination of the return temperatures, the coefficient of the common supply temperature in the total load is $\sum_b(g_{s_b}+g_{r_b})/(1+t_b g_{r_b})>0$. Each $D_j$ can therefore be bounded in terms of the temperature differences at the pipe walls, as required.

\subsection{Uniqueness of the initial ground temperature}\label{app:unique}
Consider two temperature fields at $\tau_*$ followed by the same constant groundwater velocity and the same prescribed wall temperature history. If the heat fluxes agree at every angle for all $u>0$, their difference vanishes in each mode. Omitting the subscript $+$, let $\delta\widehat u_{m,*}$ denote the difference between the two initial coefficients. For any $\epsilon>0$, the measure $\exp(-\epsilon\eta)\,\delta\widehat u_{m,*}\,\dd\rho_m$ is finite by the Cauchy--Schwarz inequality, since $\int\exp(-2\epsilon\eta)\,\dd\rho_m=-D'_m(2\epsilon)$. Its Laplace transform vanishes by Equation~\eqref{x:inherited}. Uniqueness of the transform and completeness of the radial and angular expansions then imply that the initial fields are equal almost everywhere.

\subsection{Effect of the order of the groundwater speeds}\label{app:order}
For a fixed flow direction, the heat equation can be used to examine the effect of interchanging two groundwater speeds. Let $\mathcal A_j=\Delta-\Pe_j\nabla\Phi\cdot\nabla$ denote the spatial operator in the ground heat equation over interval $j$, and let $\partial_{ij}$ denote a second derivative with respect to the Cartesian coordinates, indexed by $i,j=1,2$. For a smooth field $f$ vanishing near the wall, the product rule and $\Delta\Phi=0$ give
\begin{equation}
 (\mathcal A_2\mathcal A_1-\mathcal A_1\mathcal A_2) f
 =2(\Pe_2-\Pe_1)\sum_{i,j=1}^2
       (\partial_{ij}\Phi)(\partial_{ij}f).
 \label{x:order}
\end{equation}
The two operators generally do not commute. Interchanging the speeds can thus affect the redistribution of heat stored in the ground. For uniform flow, the right-hand side is zero. However, heat released during the two intervals may still travel different distances, as illustrated in Section~\ref{sec:matched}.

\subsection{Sign of the line source difference}\label{app:sign}
The sign of $\Delta T_{\rm ret}$ for the moving line source is obtained from the variation of $K(A,z)$ in Equation~\eqref{r:mean-line} with $z$. Termwise comparison of the Bessel series gives $I_1(x)\le(x/2)I_0(x)$ for $x\ge0$, so that
\begin{equation}
 \partial_z\log K(A,z)
 =\frac{I_1(z/(2A))/I_0(z/(2A))-z}{2A}
 \le\frac{z(1-4A)}{8A^2}.
 \label{r:sign}
\end{equation}
For $A\ge1/4$, $K$ is thus nonincreasing in $z$. Reversal reduces the displacement, since $|X(s)-u|\le X(s)+u$. As $A\ge u$, it follows that $\Delta T_{\rm ret}\ge0$ for $u\ge1/4$.

\section{Contour evaluation of the initial temperature contribution}\label{app:contour}
The projection of the initial ground temperature in Equation~\eqref{x:projection} involves oscillatory radial functions. To avoid these oscillations, a path in the complex plane is chosen such that the integrand decays exponentially with distance. Omitting the interval and mode indices, let $Y(r,h)=U(r,h)/U(1,h)$ and $\zeta=k^2+h^2$ with $\operatorname{Im}h>0$. With $u_*(r)=u_{m,*}(r)$ from Equation~\eqref{x:projection}, let $G$ be the decaying solution of $(L-\zeta)G=u_*$ with $G(1,h)=0$. Substituting $G=YV$ gives $(rY^2V')'=-rYu_*$. Integrating first from $r$ to infinity and then from the wall to $r$ gives
\begin{align}
 G(r,h)&=Y(r,h)\int_1^r\frac{1}{zY(z,h)^2}
                  \int_z^\infty Y(s,h)u_*(s)s\,\dd s\,\dd z,\nonumber\\
 -\partial_rG(1,h)&=-\int_1^\infty Y(s,h)u_*(s)s\,\dd s .
 \label{n:green}
\end{align}
The denominator in Equation~\eqref{n:green} cannot vanish on the path $\mathcal C$ defined by $h=x+\ii(b+cx)$, with $x\ge0$, $b>k$, and $0<c<1$. This is explained by the fact that a zero of the decaying solution at any $r_0\ge1$ would make $\zeta$ a Dirichlet eigenvalue on $[r_0,\infty)$. The radial operator on this interval is nonnegative, whereas $\zeta$ is negative at $x=0$ and nonreal for $x>0$.

The path must also account for the accumulation of discrete rates at $k^2$ (Proposition~\ref{pr:rates}). Consider first a single decay rate $\eta\ge0$. Let $\Gamma_\zeta$ follow the image of $\mathcal C$ from $k^2-b^2$ to infinity and return along the conjugate path. Closing $\Gamma_\zeta$ to the right encloses $\eta$ in the clockwise direction. The integral over the closing arc vanishes for $u>0$, since the limiting angles are $\pm2\arctan c$ with $c<1$. Thus, by Cauchy's integral formula,
\begin{equation}
 \exp(-\eta u)=\frac{1}{2\pi\ii}\int_{\Gamma_\zeta}
       \frac{\exp(-\zeta u)}{\eta-\zeta}\,\dd\zeta .
 \label{n:cauchy}
\end{equation}
The path lies outside $[0,\infty)$ and approaches infinity at a nonzero angle to the real axis. Therefore, $(1+\eta)/|\eta-\zeta|$ is uniformly bounded for $\eta\ge0$ and $\zeta\in\Gamma_\zeta$. Since $\int_{\Gamma_\zeta}|\exp(-\zeta u)|\,|\dd\zeta|<\infty$, the spectral theorem~\cite[Ch.~3]{teschl} gives the same integral for $\exp(-uL)u_*$ in Equation~\eqref{x:propagate} when $(\eta-\zeta)^{-1}$ is replaced by $G=(L-\zeta)^{-1}u_*$. Both the discrete rates and the continuous spectrum are thereby included.

The bound with $1+\eta$ ensures that the integrals of $\exp(-\zeta u)G$ and $\exp(-\zeta u)LG$ both converge in $L^2((1,\infty),r\,\dd r)$. To evaluate the wall heat flux, let $\xi$ be a smooth function of compact support on $[1,\infty)$ with $\xi(1)=1$. Since $G(1,h)=0$, integration by parts gives
\begin{equation}
 \partial_rG(1,h)=\langle\xi,LG\rangle_r-\langle L\xi,G\rangle_r ,
 \label{n:byparts}
\end{equation}
where $L\xi$ denotes the radial differential expression applied to $\xi$. The wall derivative can therefore be taken under the integral. For real $u_*$, $G(r,-\overline h)=\overline{G(r,h)}$. Combining the two paths and using $\dd\zeta=2h\,\dd h$ results in
\begin{equation}
 \begin{pmatrix}u^{\,i}_{m,+}(r,u)\\ q^{\,i}_{m,+}(u)\end{pmatrix}
 =\frac{2}{\pi}\operatorname{Im}\int_{\mathcal C}\exp(-\zeta u)
   \begin{pmatrix}G(r,h)\\ -\partial_rG(1,h)\end{pmatrix}h\,\dd h .
 \label{n:contour}
\end{equation}
Equation~\eqref{n:contour} evaluates the same temperature and heat flux as Equations~\eqref{x:propagate} and~\eqref{x:inherited}, respectively, but with an outgoing function that decays with distance. The factor $\exp(-\zeta u)$ decays as $x$ increases, but its maximum modulus is $\exp\{u[b^2/(1-c^2)-k^2]\}$. The choice of $b$ is therefore particularly important for long flow intervals (\ref{app:late}).

\section{Numerical resolution}\label{app:panel}
This appendix presents the parameters used in the numerical evaluation and the effect of refinement on each method.

\subsection{Time integration and spectral truncation}
On the source circle, differentiation of Equation~\eqref{m:harmonic} at $\rho=a$ and integration of the principal part from zero to $u$ give $-\exp(-z)I_{|n|}(z)/(2d)$, where $z=a^2/(2du)$ and $\exp(-z)I_{|n|}(z)\to0$ as $u\to0^+$. Only the current time step includes the one-sided jump.

For distinct circles, let $r_{xy}=|\mathbf x-\mathbf y|$ and let $\mathbf n_x$ be the outward radial unit vector on the target circle. Integration of the heat kernel gives
\begin{align}
 \int_0^uG_d(\mathbf x-\mathbf y,u')\,\dd u'
 &=\frac{\mathcal E_1(r_{xy}^2/(4du))}{4\pi d},\nonumber\\
 \int_0^u\partial_{n_x}G_d(\mathbf x-\mathbf y,u')\,\dd u'
 &=-\frac{(\mathbf x-\mathbf y)\cdot\mathbf n_x}{2\pi d r_{xy}^2}
       \exp[-r_{xy}^2/(4du)] .
\end{align}
Here, $\mathcal E_1(x)=\int_x^\infty\exp(-s)\dd s/s$ is the exponential integral. The endpoint differences in Equation~\eqref{n:panel} were projected using the periodic trapezoidal rule. Tests at fixed velocity used $\max[48,6(M+1)]$ nodes per circle, and 20 Gauss nodes in $\sqrt u$ when the source and target were on the same circle.

Let $\mathbf F$, $\mathbf Q$, and $\mathbf W$ be the vectors of $F_j$, $Q_j$, and $W_j$, respectively. Eliminating $S$ from Equation~\eqref{p:circuit} gives $\mathsf A\mathbf F+\mathsf B\mathbf Q=\mathbf h$, where $\mathsf A$ and $\mathsf B$ are the coefficient matrices of the fluid temperatures and the pipe heat transfer rates, respectively. The load vector $\mathbf h$ contains $\hat q$ in the total heat balance and zeros elsewhere. With $\mathsf G=\operatorname{diag}(g_j)$, Equation~\eqref{p:pipe} gives
\begin{equation}
 \mathbf F=(\mathsf A+\mathsf B\mathsf G)^{-1}
             (\mathbf h+\mathsf B\mathsf G\mathbf W).
 \label{a:elimination}
\end{equation}
It is assumed that the $N$ circuit conditions are independent and that the matrix is invertible.

\subsection{Verification for a prescribed wall temperature}\label{app:wallcheck}
At complex frequency $s$, Equation~\eqref{a:radial} with $\zeta=-s$ gives the decaying radial function $R$ and the unit step flux $-R_r(1)/(sR(1))$ in the Laplace domain~\cite{laplace}. Talbot and Euler-accelerated inversions used radial collocation in $1/r$ for $\Pe>0$ and the logarithmic derivative of $K_{|m|}(\sqrt{s}\,r)$ for conduction. Refining the radial grid from 64 to 88 nodes changed the sampled flux by at most $2.8\times10^{-8}$.

Nine tests were performed. These tests used cosine orders 0 and 2 for conduction, the lowest even mode at $\Pe=0.5$, 2, 4, and 6, and odd order 1, even order 2, and odd order 2 at the last three speeds, respectively. The largest relative step error was $1.7\times10^{-8}$ (81 samples). For a unit pulse of duration one, the maximum absolute error was $3.1\times10^{-8}$ (72 samples), below the difference between the inversion rules ($2.4\times10^{-6}$).

The quadrature used 18 Gauss nodes per logarithmic interval over $10^{-10}<h<140$, $\kappa\ge10^{-10}$ for the poles, and radial order 28. The low-frequency contribution for axisymmetric conduction was integrated analytically. The Bessel products were summed at 48-digit precision for $|j|\le33$. At the twelve points in Figure~\ref{f:spectrum}(a), the densities agreed within $2.3\times10^{-15}$ in relative terms. The test with uniform wall temperature used 15 even modes.

\subsection{Resolution at constant velocity}
For Table~\ref{t:fluid}, the two resolutions used $M=6,8$ and angular orders through $M+\lceil\Pe\rceil+4$. The early and late time steps were $1/64,1/128$ and $1/2,1/4$, respectively. Ten Gauss nodes were used per interval, with endpoints spaced geometrically from $10^{-8}$ to 2 and then by 2 up to $h_*=64,96$. The poles were located from sign changes in the decaying wall function down to $\kappa=10^{-8}$. A centered derivative in $\log\kappa$ gave the weights in Equation~\eqref{s:mass}.

Large decay rates contribute to the current wall increment in Equation~\eqref{n:exp} even when their step response is negligible at the end of the step. A correction is therefore required for the truncated part of the spectrum. The outgoing logarithmic derivative in Equation~\eqref{m:radial} gives the high-$h$ density $(h/\pi)[1-V/(2h^2)+O(h^{-4})]$, with shifted wall potential $V=a_m^\theta-1/4+k^2$. Integration over the step gives the correction
\begin{equation}
 \frac{2}{\pi\Delta\tau}\left[\frac1{h_*}
 -\frac{2k^2+V/2}{3h_*^3}\right]
\end{equation}
to the coefficient of the current wall increment. This correction applies only to the wall heat flux. For the ground temperature, Equation~\eqref{s:field} was evaluated by radial continuation and interpolation of the modal amplitudes.

The integral in Equation~\eqref{r:mean-line} was split at each speed change and at $s=0.001$, 0.004, 0.015, 0.06, 0.25, and 1. Increasing the number of Gauss nodes per interval from 64 to 128 changed the sampled temperature differences by less than $2\times10^{-13}$~K.

\subsection{Resolution of the groundwater histories}\label{app:histories}
In Section~\ref{sec:matched}, the three resolutions used grout orders 5, 7, 9 and initial ground orders 8, 11, 14, respectively. Same-circle integrals used 24 Gauss nodes in $\sqrt u$, and the angular quadrature used $\max[72,8(M+1)]$ nodes per circle. For the three resolutions, the time integrals of the temperature and radial derivative kernels in the grout were tabulated at 270, 410, and 600 equally spaced values of $\log u$, respectively. To evaluate the matrices in Equation~\eqref{n:panel} for unequal time steps, cubic interpolation in $\log u$ was applied to four consecutive tabulated values. On the finest grid, $\Delta\tau$ increased from $1/4096$ to $1/8$ after $\tau=12$. Comparisons used 448 observations of return temperature and flux and 22 fields, excluding $r<1.05$ locally. Sections~\ref{sec:conducting-pair} and~\ref{sec:parallel} used the two finer grids (936 and 1,872 steps).

The real spectral integrals used 6, 8, 10 Gauss nodes per interval up to $h=320,480,640$, respectively. Equation~\eqref{n:contour} used $c=0.15$ and $0<x<80$, with $b=k+1.3$ before the last change and $b=k+0.055$ thereafter. At $\tau=5$, the upper radii for Equation~\eqref{n:green} were 19, 23, 26 at spacings $1/24,1/40,1/64$, respectively. The exterior condition on $Y$ remained at infinity. The angular order was increased until the reconstruction error at 128 angles fell below $2\times10^{-6},2\times10^{-8},2\times10^{-10}$, respectively. On the finest grid, reversal required orders 38 and 39 for unequal and equal pipes, respectively, and 38 for parallel U-tubes. The $60^\circ$ turn required order 14.

\subsection{Resolution of the finite element references}\label{app:fe}
For the single U-tube in Section~\ref{sec:matched}, the three meshes had 16,584, 44,387, and 87,919 vertices and extended to radii of 192, 224, and 240, respectively. The aligned pipes used 87,552 vertices, and the parallel circuit used 44,261 and 87,636. Two backward-Euler half steps at startup and after changes in load or velocity preceded Crank--Nicolson integration. No remeshing was required.

Sections~\ref{sec:conducting-pair}, \ref{sec:gradual}, and~\ref{sec:signed-load} used the two finer single U-tube meshes. Gradual reversal used steps of $1/64$ and $1/128$ for both methods. The variable load used 1,376 and 2,752 steps with 689 fluid and flux observations and 26 fields.

For Table~\ref{t:fluid}, the early and late histories started separately from thermal equilibrium. The early single U-tube meshes had 16,942 and 37,006 vertices at radius 100. The parallel U-tubes used 20,077 and 36,791 vertices at radii 64 and 80, with 80 and 160 steps per unit time, respectively. The late calculations used radii 180 and 240, with 79,928 and 79,755 vertices on the fine single and parallel U-tube meshes, respectively. Table~\ref{t:refine} presents the effect of joint refinement of space and time for each method.
\begin{table}[!htbp]\centering\small
\caption{Effect of refinement. Fluid temperature changes are maximum absolute values over all legs at the early observation times. Field differences are relative $L^2$ errors with respect to the finer solution at $\tau=4$.}\label{t:refine}
\par\vspace{4pt}
\begin{tabular}{@{}lrrr@{}}\toprule
Quantity & $\Pe$ & Multipole refinement & FE refinement\\\midrule
Single-U legs &0.5&$6.69\times10^{-4}$&$6.16\times10^{-5}$\\
Single-U legs &4&$6.69\times10^{-4}$&$6.18\times10^{-5}$\\
Parallel-U legs &2&$6.06\times10^{-4}$&$9.69\times10^{-5}$\\
Grout field (\%) &0.5&0.0103&0.0265\\
Grout field (\%) &4&0.0218&0.0344\\
Ground field (\%) &0.5&0.0381&0.0293\\
Ground field (\%) &4&0.0649&0.0518\\\bottomrule
\end{tabular}
\end{table}

\subsection{Transfer of the ground temperature}\label{app:transfercheck}
The speed histories in Section~\ref{sec:matched} were first compared using a moving line source in a uniform stream~\cite{diao2004,soltan2024}. In this model, heat released at $\tau'$ in history $i=L,H$ is displaced by $X_i(\tau',\tau)=\int_{\tau'}^\tau\Pe_i(\xi)\,\dd\xi$. For $\tau>5$, only the heat released between 1 and 5 has different displacements. With $u=\tau-\tau'$, the temperature difference between histories $L$ and $H$ is
\begin{equation}
 \Delta\theta_{\rm line}=\int_1^5
 \frac{\exp[-y^2/(4u)]}{4\pi u}
 \left\{\exp[-(x-X_L)^2/(4u)]-\exp[-(x-X_H)^2/(4u)]\right\}\dd\tau' .
 \label{r:line}
\end{equation}
At $\tau=6$, the spatial correlation with the FE difference in Figure~\ref{f:speedplume}(a) was 0.997. The line source thus reproduced the location of the warmer region but overestimated the RMS temperature difference by 50\%.

For the decrease in speed at $\tau=5$ in history $L$, an auxiliary FE calculation retained the ground temperature and imposed zero wall temperature rise thereafter. This isolates the first term in Equation~\eqref{x:coupledflux}. Table~\ref{t:flux-transfer} presents the corresponding errors. The last two columns compare the total flux and the wall contribution alone with the coupled FE solution. Omitting the initial field while retaining the same wall temperature history increased the error from 0.194\% to 140.31\% at $u=0.125$.

\begin{table}[!htbp]\centering\small
\caption{Relative RMS errors in wall heat flux (\%) for history $L$. The first comparison isolates the initial ground temperature. The other two use the coupled FE solution.}\label{t:flux-transfer}
\par\vspace{4pt}
\begin{tabular}{@{}rrrr@{}}\toprule
$u=\tau-5$ & Initial field only & Both terms & Initial field omitted\\\midrule
0.125&0.0273&0.194&140.31\\
0.25 &0.0065&0.195&89.64\\
0.5  &0.0070&0.194&54.57\\
1    &0.0071&0.194&30.87\\\bottomrule
\end{tabular}
\end{table}

Over $0\le\tau\le1/32$, the error in wall heat flux for the single U-tube was 4.25\% (RMS error $4.03\times10^{-4}$). Grout orders 12 and 16 reduced it to 2.54\% and 2.37\%, respectively. FE refinement changed the initial flux by 3.69\%. For the complete reversal and $60^\circ$ histories, the FE refinement differences were 0.253\% and 0.268\%, respectively, compared with 0.411\% and 0.458\% for multipoles. In the parallel circuit, the error was 0.382\%, with FE and multipole refinement differences of 0.242\% and 0.831\%, respectively.

Projection at unchanged eastward flow ($\Pe=1$) changed the return temperature, local wall flux, and ground temperature by less than $8.5\times10^{-8}$. For the aligned pipes~\cite{laplace}, the centers were $(\mp40,0)$~mm, the radii were 16~mm, and $(\lambda,d,\beta_j,\chi)=(2/3,8/15,0.19302,0.11483)$. Both methods gave $F_{\rm rev}-F_{\rm cont}=-0.00811$ at $\tau=100$.

\subsection{Resolution of the gradual reversal}\label{app:gradual}
The interval means of $p_x$ follow from the primitive $-\log\cosh[2(\tau-5)]/(2\tanh 2)$. Table~\ref{t:gradual} shows that doubling $n$ at $\Delta\tau=1/128$ reduced the ground temperature error by a factor of approximately four. Note that Proposition~\ref{pr:gradual} gives a first-order bound for temperatures and no pointwise rate for flux.

\begin{table}[!htbp]\centering\small
\caption{Gradual reversal. Relative errors (\%) with respect to FE over $4\le\tau\le6$ and in $[-12,12]^2$ at $\tau=6$ for the ground. The last two rows compare successive refinements of each method.}\label{t:gradual}
\par\vspace{4pt}
\begin{tabular}{@{}lrrr@{}}\toprule
Velocity intervals & Return & Wall flux & Ground\\\midrule
2 & 0.187 & 1.35 & 1.63 \\
4 & 0.0601 & 0.596 & 0.408 \\
8 & 0.0139 & 0.280 & 0.101 \\
16 & 0.00468 & 0.214 & 0.0265 \\
\midrule
Multipole refinement, $n=16$ & 0.00315 & 0.477 & 0.0129 \\
FE refinement & 0.00802 & 0.288 & 0.0119 \\
\bottomrule

\end{tabular}
\end{table}

\subsection{Transfer after extended heat injection}\label{app:late}
After reversal, $\exp(-k\Phi)$ in Equation~\eqref{x:transfer} grows as $\exp(kr)$ along the preceding plume. In the wall flux integral of Equation~\eqref{n:green}, this growth is offset by the decay of $Y$. To reduce cancellation, the angular modes $G_m$ in Equation~\eqref{n:green} were combined into a single field $P$ before integration. With $\mathcal L=-\Delta+2k\nabla\Phi\cdot\nabla$ and $\Delta\Phi=0$, Equation~\eqref{m:gauge} gives in the new flow coordinates
\begin{equation}
 P=\exp(k\Phi)\sum_m A_m G_m,\;
 (\mathcal L-\zeta)P=\exp(k\Phi)\sum_m A_m u_{m,*}=\theta_*(r,\vartheta+\gamma_+),
 \; P(1,\vartheta,h)=0 .
 \label{a:recombined}
\end{equation}
Multiplication by $\cos\vartheta$ and $\sin\vartheta$ couples adjacent Fourier harmonics. The radial Taylor expansions were matched in value and derivative. For an eigenvalue $\ell$ of the projected multiplication by $\Pe\cos\vartheta$, neglecting terms of order $1/r$ at large $r$ gives the decaying exponent $(\ell-\sqrt{\ell^2-4\zeta})/2$, where the square root has a positive real part. The two resolutions used Fourier orders 28 and 39, Taylor degrees 10 and 12, and asymptotic conditions at 165 and 192 radii, respectively. The initial field was sampled to $r=140$.

For $c=0.15$ and $b=k+0.055$, the exponent following Equation~\eqref{n:contour} reaches 5.21 at $\Pe=1$ and $u=80$, and 32.0 at $\Pe=4$ and $u=100$. Cancellation should therefore be checked at higher speeds. Integration extended to $x=80$ for flux and 32 for temperature, with initial time steps of $1/128$ and $1/256$ after reversal.

\begin{table}[!htbp]\centering\small
\caption{Effect of the upper integration limit $R$ in Equation~\eqref{n:green} on the return temperature and wall heat flux. Maxima and relative errors (Equation~\eqref{v:history}) refer to $I=[\tau_*,100]$.}\label{t:late-cutoff}
\par\vspace{4pt}
\begin{tabular}{@{}rrrrrr@{}}\toprule
$\tau_*$ & $R$ & $\max F_{\rm ret}$ & $F_{\rm ret}(100)$ & $e_I(F_{\rm ret})$ (\%) & $e_I(q_w)$ (\%)\\\midrule
20 & 26  & 0.38721 & 0.32972 & 0.0825 & 0.1901\\
   & 60  & 0.38721 & 0.32972 & 0.0313 & 0.1903\\[2pt]
50 & 26  & 0.39034 & 0.33018 & 3.893  & 0.7482\\
   & 112 & 0.39034 & 0.34394 & 0.0250 & 0.1889\\\bottomrule
\end{tabular}
\end{table}

Table~\ref{t:late-cutoff} presents the effect of the upper limit of integration in Equation~\eqref{n:green}. Only this limit was varied, and the boundary condition at infinity was unchanged. Reducing the tolerance on $|\theta_*|$ beyond $R$ from $10^{-8}$ to $10^{-11}$ increased $R$ from 52 to 60 and from 100 to 112 for $\tau_*=20$ and 50, respectively. For $\tau_*=50$, increasing $R$ from 26 to 112 reduced the return temperature error following reversal from 3.89\% to 0.025\%. The two finer resolutions in \ref{app:histories} and \ref{app:fe} were used. At $\tau=100$, the far-field errors west of the borehole were 0.0997\% and 0.0682\%, below the FE refinement differences of 0.190\% and 0.115\%, respectively.

\FloatBarrier

\section*{CRediT authorship contribution statement}
\noindent\textbf{Carlos Prieto}\\
Conceptualization, Methodology, Software, Validation, Formal analysis, Investigation, Data curation, Visualization, Writing -- original draft, Writing -- review \& editing.

\section*{Data availability}
The multipole and FE solvers, input histories, quadrature settings and \href{https://github.com/carpric/ghe-multipole-time/tree/5f91e52776b5141c3e48f575ec602431f178d612}{verification data} are available at \url{https://github.com/carpric/ghe-multipole-time}.

\medskip\noindent\textbf{Funding.} This research did not receive any specific grant from funding agencies in the public, commercial, or not-for-profit sectors.

\smallskip\noindent\textbf{Declaration of competing interest.} The author declares no competing interests.
\section*{Declaration of generative AI and AI-assisted technologies in the manuscript preparation process}
The author used OpenAI's ChatGPT for formatting and language editing. The author is responsible for reviewing the work and for the content of the manuscript.

\setlength{\bibsep}{3pt plus 1pt minus 1pt}
\begingroup\small\singlespacing

\endgroup

\end{document}